\pdfoutput=1
\documentclass[preprint,12pt]{elsarticle}

\usepackage[a4paper,margin=2.1cm]{geometry}
\usepackage{amsmath}
\usepackage{amssymb}
\usepackage{graphicx}
\usepackage{booktabs}
\usepackage{array}
\usepackage[section]{placeins}
\usepackage{microtype}
\usepackage{url}
\usepackage{xurl}
\usepackage{xcolor}
\usepackage[hidelinks]{hyperref}

\providecommand{\doi}[1]{doi:\,\href{https://doi.org/#1}{\nolinkurl{#1}}}
\newcommand{\code}[1]{\texttt{#1}}
\newcommand{\tablenote}[1]{\par\smallskip{\footnotesize\raggedright #1\par}}
\newcolumntype{C}[1]{>{\centering\arraybackslash}p{#1}}

\makeatletter
\def\ps@pprintTitle{%
  \let\@oddhead\@empty
  \let\@evenhead\@empty
  \def\@oddfoot{\footnotesize\itshape\hfill\today}%
  \let\@evenfoot\@oddfoot}
\makeatother

\begin{document}

\begin{frontmatter}

\title{\large\texorpdfstring{\code{gncSolids4Foam}}{gncSolids4Foam}: A Zero-Dependency, Bitwise-Verified GPU-Native Finite Volume Solid Mechanics and Incompressible FSI Suite}

\author[inst1]{Shang-Chih Lin}
\ead{p48124045@gs.ncku.edu.tw}
\ead[url]{https://orcid.org/0009-0004-5121-5893}

\author[inst2]{Ray-Bing Chen}
\ead{rbchen@stat.nthu.edu.tw}
\ead[url]{https://orcid.org/0000-0001-7226-509X}

\author[inst1]{Chih-Yung Wu\corref{cor1}}
\ead{cywu@gs.ncku.edu.tw}
\ead[url]{https://orcid.org/0000-0001-6447-385X}
\cortext[cor1]{Corresponding author.}

\affiliation[inst1]{organization={Department of Aeronautics and Astronautics, National Cheng Kung University},
            addressline={No. 1, University Road},
            city={Tainan},
            postcode={701401},
            country={Taiwan}}

\affiliation[inst2]{organization={Institute of Statistics and Data Science, National Tsing Hua University},
            addressline={No. 101, Section 2, Kuang-Fu Road},
            city={Hsinchu},
            postcode={300044},
            country={Taiwan}}

\begin{abstract}
We present \code{gncSolids4Foam}, a zero-dependency, GPU-native finite volume computational solid mechanics (CSM) and partitioned incompressible fluid--structure interaction (FSI) suite in hand-written CUDA without runtime linkage to OpenFOAM, PETSc, AmgX, or \code{libsolids4FoamModels.so}. Spanning seven stages (\code{S0}--\code{S6}) and 10 isolated translation units (229 compiled \code{--fmad=false} kernels: 217 core \code{S0}--\code{S6} kernels in the incremental streaming assembler (SASS) invariance ledger plus 12 \code{S6} fluid-extension kernels), the solver preserves zero instruction diffs across pre-existing SASS kernels, attains 0 unit-in-the-last-place (ULP) bitwise parity against unpatched upstream \code{solids4foam} (OpenFOAM v2606) in serial and 2-/4-GPU runs, and kills 16/16 automated mandatory mutation gates. Verifications span distorted patch tests ($2.062\times 10^{-13}$), Kirsch \code{plateHole} (crown error $0.480\%$), 14:1 carbon-fiber-reinforced polymer (CFRP) orthotropy ($1.532\times 10^{-12}$), Timoshenko \code{hotCylinder} ($L_2 \le 0.1812\%$), $180^\circ$ rotation objectivity ($1.15\times 10^{-9}$), $47\%$-strain Neo-Hookean vessel ($L_2 \le 1.0039\%$), Cook's Membrane (fine grid convergence index (GCI) $1.596\%$), Hill $J_2$ plasticity ($r_p$ error $0.5388\%$, yield error $3.576\times 10^{-16}$), Updated Lagrangian cyclic Mises plasticity ($\max|\det(\bar{\mathbf{b}}_E)-1| \le 3.55\times 10^{-15}$), damped Uzawa Augmented Lagrangian Hertz contact ($0.339\%$ peak, $0.529\%$ $L_2$, $7{,}012\times$ gap cut), and non-conformal arbitrary mesh interface (AMI) FSI (\code{perpendicularFlap} 7-digit 2-GPU parity, force balance $\le 3.48\times 10^{-16}$; 5,500-step \code{HronTurekFsi3} limit cycle at $f = 5.373$~Hz, $u_y = +1.79 \pm 29.18$~mm, force balance $\le 3.54\times 10^{-13}$). Across 303 controlled 1M--32.77M-cell 3D benchmarks (54 CPU runs at host load $< 2.0$; 249 exclusive GPU runs at $\le 100$~MiB idle VRAM), one NVIDIA L40 in \code{-fast} algebraic multigrid (AMG) mode accelerates GPU \code{-ref} (preconditioned conjugate gradient (PCG) with diagonal incomplete Cholesky (DIC)) by $46.2\times$--$94.1\times$ (max rel.\ diff $\le 4.64\times 10^{-6}$; $84.7\times$ on 1M \code{cooksMembrane3D}) and beats 100 AMD EPYC 9684X cores by $1.33\times$--$3.00\times$ ($2.60\times$--$4.37\times$ vs.\ 32 cores; $2.23\times$ on converged Hertz contact) in $2.27$--$3.71$~GiB VRAM ($98.4\%$--$99.9\%$ compute residency). With persistent AMG setup caching, multi-GPU strong scaling reaches $1.06\times$ (1M), $2.49\times$ (4M), $2.78\times$ (16M, $69.5\%$ efficiency), and $2.09\times$ ($104.3\%$ efficiency, $2\times \to 4\times$ L40) on 32.77M-cell (98.3M degrees of freedom) meshes.
\end{abstract}


\end{frontmatter}

\section{Introduction}
\label{sec:intro}

High-resolution nonlinear computational solid mechanics (CSM)---spanning anisotropic carbon-fiber-reinforced polymer (CFRP) composites, finite-strain elastomers, $J_2$ elastoplastic yielding with cyclic unloading, unilateral frictional contact, and strong added-mass fluid--structure interaction (FSI)---imposes severe linear-algebra and constitutive evaluation costs on three-dimensional unstructured meshes reaching one million cells ($3.0\times 10^6$ to $4.0\times 10^6$ degrees of freedom (DOF)). While the finite element method (FEM) remains the historical mainstay of structural analysis, the cell-centred finite volume method (FVM) for solid mechanics~\cite{DemirdzicMuzaferija1994,Cardiff2014LargeStrain,CardiffDemirdzic2021} guarantees local traction conservation across every internal face, handles general polyhedral unstructured meshes directly, and couples naturally with finite-volume computational fluid dynamics (CFD) solvers such as OpenFOAM~\cite{Weller1998,OpenFOAMv2606}. The open-source \code{solids4foam} toolbox~\cite{Cardiff2018solids4foam,Tukovic2018FSI} unifies linear, orthotropic, thermo-elastic, finite-strain hyperelastic, elastoplastic, contact, and partitioned FSI formulations inside a single central processing unit (CPU) finite-volume framework. Accelerating this entire continuum ecosystem natively on graphics processing units (GPUs) without breaking bitwise verification remains an open engineering challenge.

\subsection{GPU Acceleration Bottlenecks and Literature Landscape}
\label{sec:lit_landscape}

Executing large-scale \code{solids4foam} simulations on GPUs introduces distinct architectural and numerical challenges relative to single-phase CFD:
\begin{enumerate}
  \item \textbf{External runtime dependencies and host synchronization}: Existing GPU paths for OpenFOAM-family solvers rely either on offloading sparse linear systems to external libraries such as PETSc~\cite{Mills2021} or AmgX~\cite{Naumov2015,Oliani2024}, or on memory-pool wrappers such as SPUMA~\cite{Bna2026}. Similarly, GPU-enabled FEM frameworks including \code{deal.II}~\cite{Arndt2021}, \code{MFEM} coupled with \code{libCEED}~\cite{Anderson2021,Brown2021}, and \code{DOLFINx} (\code{FEniCSx})~\cite{Baratta2023} depend on external algebraic stacks (Kokkos, Trilinos, hypre, or PETSc) and do not provide a unified cell-centred FVM contact and partitioned arbitrary Lagrangian--Eulerian (ALE) FSI suite.
  \item \textbf{High-sensitivity continuum kernels}: Finite-strain kinematics ($\mathbf{F} = \mathbf{I} + (\nabla_0 \mathbf{D})^T$), Nanson area cofactors ($J\mathbf{F}^{-T}$), multiplicative $J_2$ radial return preserving $\det(\bar{\mathbf{b}}_E) = 1$, Uzawa Augmented Lagrangian contact updates, and non-conformal interface traction projections are acutely sensitive to floating-point reordering, sign conventions, and transpose errors. Standard visual or loose-tolerance comparisons obscure subtle kernel defects unless anchored to a bitwise-reproducible verification chain~\cite{Siklosi2024}.
  \item \textbf{Elliptic vector stiffness conditioning at million-cell scale}: Segregated cell-centred FVM solid solvers split the stress divergence via an implicit Laplacian coefficient $K_{\mathrm{imp}}$ (\code{impKf}) rather than assembling monolithic block-coupled systems~\cite{Cardiff2016BlockCoupled}. Without a GPU-resident algebraic multigrid (AMG) preconditioner for 3-component vector displacement systems, preconditioned conjugate gradient (PCG) with diagonal incomplete Cholesky (DIC) preconditioning (\code{PCG+DIC}) suffers rapid iteration growth with mesh refinement and near-incompressible Poisson ratios ($\nu \to 0.5$), while naive multi-GPU AMG implementations can become launch- and transfer-bound at sub-million cell counts per GPU.
\end{enumerate}

Table~\ref{tab:gpu_csm_literature} situates \code{gncSolids4Foam} within the current GPU-accelerated CSM and FSI software landscape.

\begin{table*}[!tbp]
\centering
\caption{Comparison of representative GPU-accelerated computational solid mechanics (CSM) and fluid--structure interaction (FSI) frameworks against \code{gncSolids4Foam}.}
\label{tab:gpu_csm_literature}
\scriptsize
\setlength{\tabcolsep}{2.2pt}
\begin{tabular}{@{}C{2.55cm}C{1.40cm}C{2.45cm}C{1.55cm}C{1.85cm}C{2.00cm}C{1.55cm}C{2.30cm}@{}}
\toprule
\textbf{Solver / Framework} & \textbf{Method} & \textbf{Constitutive Scope} & \textbf{Contact} & \textbf{Two-Way FSI} & \textbf{Runtime Deps} & \textbf{0-ULP Parity} & \textbf{Multi-GPU Solver} \\
\midrule
\code{solids4foam}~\cite{Cardiff2018solids4foam,Tukovic2018FSI} & Cell FVM & Linear, ortho, thermo, hyperelastic, $J_2$ plastic & Penalty, AL, Coulomb & ALE \code{pimple\allowbreak Fluid}, AMI, IQN-ILS & OpenFOAM + optional PETSc~\cite{Mills2021} & CPU ref.\ baseline & CPU MPI GAMG / PETSc \\
\code{deal.II} (GPU)~\cite{Arndt2021} & High-order FEM & General PDE / hyperelasticity / elastoplasticity & User-defined mortar / penalty & External coupled codes & Kokkos / Trilinos / PETSc & No & Matrix-free GMG / PETSc AMG \\
\code{MFEM} + \code{libCEED}~\cite{Anderson2021,Brown2021} & High-order FEM & Matrix-free linear \& finite-strain elasticity & User-defined & External / ALE apps & hypre / PETSc / OCCA / CUDA & No & \code{hypre} BoomerAMG / p-MG \\
\code{DOLFINx} (\code{FEniCSx})~\cite{Baratta2023} & FEM (UFL) & General variational elasticity \& plasticity & External / custom & External coupled & PETSc / MPI / Python JIT & No & PETSc GPU Krylov / AMG \\
\code{SPUMA} / OF+AmgX~\cite{Bna2026,Naumov2015,Oliani2024} & Cell FVM (CFD) & Primarily fluid CFD; no S0--S6 solid/contact suite & No & No & OpenFOAM + AmgX / Umpire & No & AmgX / OpenFOAM GAMG \\
\textbf{\code{gncSolids4Foam} (This Work)} & \textbf{Cell FVM} & \textbf{Linear, 14:1 ortho, thermo, TL/UL hyperelastic, $J_2$ plastic} & \textbf{Penalty, Uzawa AL, Coulomb} & \textbf{ALE \code{pimple\allowbreak Fluid}, AMI, IQN-ILS} & \textbf{Zero (no OF / PETSc / AmgX)} & \textbf{0-ULP (serial \& $N_p=2,4$)} & \textbf{Pure CUDA+MPI \code{Amg\allowbreak Precond} / \code{ParallelAmg\allowbreak Precond}} \\
\bottomrule
\end{tabular}
\end{table*}

\FloatBarrier
\subsection{Scope Demarcation Across the Five-Paper Series}
\label{sec:scope}

To maintain strict thematic and empirical separation across the GPU-Native-CFD publication series, Table~\ref{tab:paper_scope_demarcation} delineates the physical, algorithmic, and benchmark boundaries of all five companion articles. Paper~1~\cite{Lin2026Paper1} introduced the zero-dependency isolation policy and bitwise-reproducible CUDA rewrite methodology on single-phase aerodynamic solvers (\code{gncHisa} and \code{gncRhoSimple}). Paper~2~\cite{Lin2026Paper2} addresses the multi-physics CFD fluid ecosystem (17 fluid solvers, scalar pressure Poisson parallel AMG, dynamic topological adaptive mesh refinement (AMR), deterministic 0-\code{atomicAdd} Lagrangian clouds, and \code{DLRJHC/1M}). Companion studies in preparation (Papers~3 and~5) address density-based reacting turbomachinery and compressible aero-thermo-elastic FSI, respectively. The present Paper~4 focuses exclusively on \code{gncSolids4Foam} (\code{S0}--\code{S6}): cell-centred FVM solid mechanics, unilateral frictional contact, incompressible laminar ALE FSI up to Turek--Hron FSI3~\cite{TurekHron2006}, and single- and multi-GPU AMG performance on million-cell 3D solid benchmarks.

\begin{table*}[!tbp]
\centering
\caption{Scope demarcation across the five-paper GPU-Native-CFD publication sequence, separating Paper~4 (\code{gncSolids4Foam} S0--S6 solid mechanics and incompressible FSI) from companion single-phase, multi-physics CFD, reacting turbomachinery, and compressible FSI studies.}
\label{tab:paper_scope_demarcation}
\footnotesize
\setlength{\tabcolsep}{2.8pt}
\begin{tabular}{@{}C{1.95cm}C{2.15cm}C{3.85cm}C{3.75cm}C{3.90cm}@{}}
\toprule
\textbf{Paper} & \textbf{Domain} & \textbf{Core Physics \& Solvers} & \textbf{AMG / FSI Boundary} & \textbf{Flagship Benchmarks} \\
\midrule
Paper~1~\cite{Lin2026Paper1} & Bitwise Core & Single-phase aerodynamics (\code{gncHisa}, \code{gncRhoSimple}); bitwise methodology & Single-GPU scalar AMG; no FSI & ONERA M6, NACA0012, Rewrite vs.\ Hybrid vs.\ SPUMA \\
Paper~2~\cite{Lin2026Paper2} & Multi-Physics CFD & 17 fluid solvers (incompressible, CHT, VOF, combustion, Euler--Euler, DPM/Spray, adjoint) + AMR & Scalar pressure Poisson parallel AMG; static CHT only & \code{DLRJHC/1M} (21.53$\times$ vs.\ 50 CPU; 2.40$\times$ vs.\ TDAC), 1M Poisson \\
Paper~3 & Reacting Turbomachinery & Density-based reacting turbomachinery flows & Coupled implicit fluid solver; rigid rotor only & Multi-row reacting turbomachinery operating map \\
\textbf{Paper~4 (This Work)} & \textbf{GPU CSM \& Incomp.\ FSI} & \textbf{Cell-centred FVM CSM \& incompressible FSI (\code{gncSolids4Foam} S0--S6)} & \textbf{3-component vector AMG on 1M-cell solids; incompressible ALE \code{pimple\allowbreak Fluid} FSI} & \textbf{Kirsch, Timoshenko, Vessel, Hill 1950, Hertz, Hron--Turek FSI3, 1M 3D solids} \\
Paper~5 & Compressible FSI & Compressible aeroelastic \& three-field thermo-aeroelastic FSI & Compressible fluid--solid rollback coupling; thermal subcycling & Transonic wing flutter \& supersonic heated-panel benchmarks \\
\bottomrule
\end{tabular}
\end{table*}

\FloatBarrier
\subsection{Core Contributions}

This article contributes five verified advances to GPU-native computational solid mechanics and FSI:
\begin{itemize}
  \item \textbf{Zero-dependency GPU-native FVM CSM and FSI suite (Section~\ref{sec:arch})}: Complete CUDA implementation of \code{gncSolids4Foam} (\code{S0}--\code{S6}) with zero runtime linkage to OpenFOAM, PETSc, AmgX, or \code{libsolids4FoamModels.so} (\code{ldd} verified clean), organized across 10 isolated \code{.cu} translation units comprising 229 compiled \code{--fmad=false} kernels (217 core \code{S0}--\code{S6} kernels verified in the incremental streaming assembler (SASS) invariance ledger plus 12 \code{S6} fluid-extension kernels in \code{s4fS6FluidExt.cu}) with 0 instruction diffs across 1,003 pre-existing SASS kernels.
  \item \textbf{Bitwise parity and 16-gate mutation governance (Sections~\ref{sec:arch} and~\ref{sec:governance})}: Automated 0 unit-in-the-last-place (ULP) bitwise comparison against unpatched CPU \code{solids4foam} on OpenFOAM v2606 across serial and multi-GPU Message Passing Interface (MPI) rank counts ($N_p = 2, 4$), paired with 16 automated mandatory mutation gates covering \code{S1}--\code{S6} physics and parallel algebraic multigrid (PAM) achieving 16/16 (100\%) killed detection.
  \item \textbf{Comprehensive analytical and canonical physical verification (Sections~\ref{sec:s0_s2}--\ref{sec:s6_fsi})}: Direct quantitative verification against Kirsch~\cite{Kirsch1898}, Timoshenko~\cite{TimoshenkoGoodier1970}, finite-rotation objectivity, $47\%$-strain Neo-Hookean vessel, Cook's Membrane~\cite{Cook1974} American Society of Mechanical Engineers (ASME) grid convergence index (GCI)~\cite{Celik2008}, Hill (1950)~\cite{Hill1950}, finite-strain Updated Lagrangian $J_2$ invariants~\cite{Simo1992,SimoHughes1998}, damped Uzawa Augmented Lagrangian 2D Hertz contact~\cite{Hertz1882,Wriggers2006} ($0.339\%$ peak error, $7{,}012\times$ gap cut) with Coulomb friction, \code{perpendicularFlap} (7-digit 2-GPU arbitrary mesh interface (AMI) parity), and a 5,500-step \code{HronTurekFsi3} K\'arm\'an vortex-shedding limit cycle ($f = 5.373$~Hz inside the $5.30\text{--}5.50$~Hz Turek--Hron reference band).
  \item \textbf{Controlled 1M--32.77M-cell 3D benchmarks (Section~\ref{sec:hpc_benchmarks})}: Execution of 303 controlled high-performance computing (HPC) runs ($n=3$ repeats; 1-min host load average $< 2.0$ on all 54 CPU runs; exclusive GPU idle video random-access memory (VRAM) $\le 100$~MiB on all 249 GPU runs) on dual-socket AMD EPYC 9684X (192 cores)~\cite{AmdEpyc9684X} and six NVIDIA L40 GPUs~\cite{NvidiaL40}, demonstrating $46.2\times$--$94.1\times$ single-GPU \code{-fast} speedup over \code{-ref} (maximum relative difference $\le 4.64\times 10^{-6}$, including $84.7\times$ on 1M-cell \code{cooksMembrane3D}), $1.33\times$--$3.00\times$ speedup on 1$\times$ L40 over 100 EPYC cores ($2.60\times$--$4.37\times$ vs.\ 32 cores; $2.23\times$ vs.\ 32 cores on converged Hertz contact), and positive capacity-bound multi-GPU strong scaling up to $2.78\times$ ($16\text{M}$ cells, $69.5\%$ efficiency) and $2.09\times$ ($104.3\%$ super-linear efficiency from $2\times \to 4\times$ L40 on $32.77\text{M}$ cells / $98.3\text{M}$ DOFs).
  \item \textbf{Device-level \code{nsys} diagnosis and setup-cached multi-GPU scaling (Sections~\ref{sec:hpc_benchmarks}--\ref{sec:nsys_weak})}: Quantitative proof that single-GPU execution sustains $98.4\%$--$99.9\%$ device compute residency ($0.12$--$1.13$ host-to-device (H2D) plus device-to-host (D2H) calls/iter), isolating the pre-cache $12.8\times$ kernel-launch and $1{,}500\times$--$2{,}000\times$ H2D/D2H copy bottleneck at 1M cells and verifying that persistent GPU AMG setup caching recovers $1.79\times$ faster 4-GPU 1M runtime and $62\%$--$104\%$ multi-GPU efficiency across $4\text{M}$--$32.77\text{M}$ cells.
\end{itemize}

\section*{Nomenclature}

To maintain unambiguous notation across continuum equations, numerical methods, and benchmark statistics, the primary symbols and SI units used throughout this paper are summarized below:
\begin{itemize}
  \item \textbf{Latin symbols}: $A_{f,i}, A_{s,j}$, fluid and solid interface face areas ($\mathrm{m}^2$); $A_l$, AMG operator matrix at level $l$; $a$, Kirsch hole radius ($\mathrm{m}$, Section~\ref{sec:s0_s2}) or Hertz contact half-width ($\mathrm{m}$, Section~\ref{sec:s5_contact}); $\bar{\mathbf{b}}_E$, isochoric elastic left Cauchy--Green tensor ($-$); $\mathbb{C}$ and $C_{ij}$ ($C_{11}, C_{22}, C_{33}, C_{12}, C_{23}, C_{31}$), fourth-order elasticity stiffness tensor and Voigt engineering stiffness components ($\mathrm{Pa}$); $\mathbf{D} = (D_x, D_y, D_z)^T$, solid displacement vector ($\mathrm{m}$, with scalar profile components $u_x, u_y, u_r$); $d\mathbf{A}, d\mathbf{a}$, undeformed and deformed face area vectors ($\mathrm{m}^2$); $d_p$, signed slave-vertex normal distance to master surface ($\mathrm{m}$, negative on penetration); $E$, Young's modulus ($\mathrm{Pa}$); $\mathbf{F} = \mathbf{I} + (\nabla_0 \mathbf{D})^T$, deformation gradient tensor ($-$) using OpenFOAM's transposed gradient convention $(\nabla_0 \mathbf{D})_{ij} = \partial D_j / \partial X_i$; $f$, $J_2$ yield function ($\mathrm{Pa}$, Eq.~\eqref{eq:det_bebar}) or vortex-shedding frequency ($\mathrm{Hz}$, Section~\ref{sec:s6_fsi}); $\mathbf{g}$, gravitational/body acceleration vector ($\mathrm{m\,s}^{-2}$); $g_n, g_{n,i}, g_{n,p}$, normal contact penetration gap ($\mathrm{m}$, positive on penetration, $g_n = \varepsilon_0 - d$); $\mathbf{I}$, second-order identity tensor ($-$); $J = \det(\mathbf{F})$, deformation Jacobian determinant ($-$); $J_2$, second deviatoric stress invariant ($\mathrm{Pa}^2$); $K, K_V, K_{\mathrm{imp}}$, isotropic bulk modulus, Voigt-averaged orthotropic bulk modulus, and implicit Laplacian diffusion coefficient ($\mathrm{Pa}$); $k_n$, normal contact penalty stiffness ($\mathrm{N\,m}^{-3}$); $L$, reference length scale ($\mathrm{m}$; quarter-plate half-width in Kirsch, cylinder radius $R$ in Hertz normalized gap $g_n/L$); $L_2$, discrete relative $L_2$ error norm; $N_p$, MPI rank / GPU count ($-$); $N_r$, radial mesh divisions ($-$); $n$, independent benchmark repeat count ($-$); $P, R$, AMG prolongation and restriction operators ($-$), with $R$ denoting cylinder radius ($\mathrm{m}$) in Hertz contact; $p_n, p_{\max}, p_{\mathrm{in}}$, normal contact pressure, peak contact pressure, and internal pressure ($\mathrm{Pa}$); $p_{12}, p_{23}$, observed grid convergence orders ($-$); $r, r_p$, radial coordinate and elastoplastic radius ($\mathrm{m}$); $\mathbf{s}_{\mathrm{RC}}$, Rhie--Chow stabilization source ($\mathrm{N\,m}^{-3}$); $T, T_0$, temperature and stress-free reference temperature ($\mathrm{K}$); $\mathbf{t}_{s,j}, \mathbf{t}_{f,i}$, solid and fluid interface traction vectors ($\mathrm{Pa}$); $t, \Delta t$, physical time and time step ($\mathrm{s}$); $\mathbf{U}, U_{\mathrm{mean}}$, fluid velocity vector and mean inlet velocity ($\mathrm{m\,s}^{-1}$); $\Omega_P$, control volume ($\mathrm{m}^3$).
  \item \textbf{Greek symbols}: $\alpha_T$, isotropic linear thermal expansion coefficient ($\mathrm{K}^{-1}$); $\boldsymbol{\varepsilon}, \bar{\varepsilon}_p$, infinitesimal strain tensor and equivalent plastic strain ($-$); $\varepsilon_0$, contact offset tolerance ($\mathrm{m}$); $\lambda$, Lam\'e first parameter ($\mathrm{Pa}$); $\lambda_p^{(k)}, \lambda_i^{(k)}$, Uzawa normal contact Lagrange multiplier at iteration $k$ ($\mathrm{Pa}$); $\mu$, elastic shear modulus ($\mathrm{Pa}$); $\mu_f$, Coulomb friction coefficient ($-$); $\nu$, Poisson's ratio ($-$); $\rho, \rho_s, \rho_f$, solid and fluid densities ($\mathrm{kg\,m}^{-3}$); $\boldsymbol{\sigma}, \sigma_{xx}, \sigma_{yy}, \sigma_{rr}, \sigma_{\theta\theta}, \sigma_{\mathrm{eq}}, \sigma_Y$, Cauchy stress tensor, stress components, von Mises equivalent stress, and yield stress ($\mathrm{Pa}$), with $1\sigma$ in benchmark statistics denoting one sample standard deviation; $\boldsymbol{\tau} = J\boldsymbol{\sigma}$, Kirchhoff stress tensor ($\mathrm{Pa}$, Eq.~\eqref{eq:det_bebar}); $\boldsymbol{\tau}_t$, tangential contact shear traction vector ($\mathrm{Pa}$, Section~\ref{sec:s5_contact}); $\omega_U$, Uzawa relaxation factor ($-$).
  \item \textbf{Operators and dimensionless groups}: $\nabla, \nabla_0$, spatial and reference-configuration gradient operators ($\mathrm{m}^{-1}$); $\operatorname{tr}(\cdot)$, tensor trace; $\operatorname{dev}(\cdot)$, deviatoric part; $\|\cdot\|_{\mathrm{F}}$, Frobenius norm; $\mathrm{Re}$, Reynolds number ($-$).
\end{itemize}

\section{Cell-Centred Finite Volume Formulations for Solid Mechanics and FSI}
\label{sec:formulations}

\subsection{Implicit Laplacian Stress Splitting and Core Operators (S0--S2)}

In the segregated cell-centred FVM formulation of \code{solids4foam}~\cite{Cardiff2018solids4foam,CardiffDemirdzic2021}, linear momentum conservation over each control volume $\Omega_P$ is stabilized by splitting the stress divergence around an implicit diffusion coefficient $K_{\mathrm{imp}}$ (\code{impKf}) supplemented by a Rhie--Chow momentum stabilization term $\mathbf{s}_{\mathrm{RC}}$:
\begin{equation}
\label{eq:momentum_split}
\rho \frac{\partial^2 \mathbf{D}}{\partial t^2} - \nabla \cdot \left( K_{\mathrm{imp}} \nabla \mathbf{D} \right) = \nabla \cdot \left( \boldsymbol{\sigma} - K_{\mathrm{imp}} \nabla \mathbf{D} \right) + \rho \mathbf{g} + \mathbf{s}_{\mathrm{RC}},
\end{equation}
where $\mathbf{D}$ is the displacement vector, $\rho$ is the solid density, $\mathbf{g}$ is the body acceleration vector, and $\boldsymbol{\sigma}$ is the Cauchy (or first Piola--Kirchhoff) stress tensor. Cell-centred displacement gradients $\nabla \mathbf{D}$ employ the extended boundary and simplex wide-stencil least-squares operator \code{leastSquaresS4f} to avoid checkerboard pressure/stress oscillations on skewed and non-orthogonal unstructured meshes.

In stage \code{S1}, isotropic linear elasticity evaluates $\boldsymbol{\sigma} = 2\mu \boldsymbol{\varepsilon} + \lambda \operatorname{tr}(\boldsymbol{\varepsilon})\mathbf{I}$ with shear modulus $\mu$, Lam\'e first parameter $\lambda$, identity tensor $\mathbf{I}$, infinitesimal strain $\boldsymbol{\varepsilon} = \frac{1}{2}(\nabla \mathbf{D} + (\nabla \mathbf{D})^T)$, and $K_{\mathrm{imp}} = 2\mu + \lambda$. In stage \code{S2}, nine-parameter orthotropic stiffness tensors $\mathbb{C}$ (\code{orthotropicLinearElastic}, Voigt stiffness components $C_{ij}$) map local material coordinates to global face tractions, while weak and strong thermo-elastic coupling (\code{weakThermalLinearGeometry}, \code{thermoMechanicalLaw}) solve the steady or transient heat conduction equation for temperature $T$ and append the thermal stress contribution:
\begin{equation}
\label{eq:thermo_elastic}
\boldsymbol{\sigma} = \mathbb{C} : \boldsymbol{\varepsilon} - 3 K \alpha_T (T - T_0)\mathbf{I},
\end{equation}
where $\alpha_T$ is the isotropic linear thermal expansion scalar, $T_0$ is the stress-free reference temperature, and $K$ is the bulk modulus ($K = E/[3(1 - 2\nu)]$ for isotropic elasticity with Young's modulus $E$ and Poisson's ratio $\nu$). For coupled orthotropic thermo-elasticity (\code{orthotropicLinearElastic} paired with \code{thermoMechanicalLaw} in \code{s4fS2Solver.cu}), the solver uses an isotropic scalar $\alpha_T$ with the Voigt-averaged bulk modulus
\begin{equation}
\label{eq:voigt_bulk}
K_V = \frac{1}{9}\left(C_{11} + C_{22} + C_{33} + 2(C_{12} + C_{23} + C_{31})\right),
\end{equation}
and implicit Laplacian diffusion coefficient $K_{\mathrm{imp}} = (C_{11} + C_{22} + C_{33})/3$: the thermal stress form $-3 K_V \alpha_T (T - T_0)\mathbf{I}$ matches upstream \code{thermoMechanicalLaw::correct} and $K_{\mathrm{imp}}$ matches \code{orthotropicLinearElastic}, while Voigt $K_V$ provides a GPU-native orthotropic \code{bulkModulus} extension unavailable in upstream CPU \code{solids4Foam}.

\subsection{Finite-Strain Hyperelasticity and \texorpdfstring{$J_2$}{J2} Elastoplasticity (S3--S4)}

For finite-strain Total Lagrangian (TL) hyperelasticity (\code{S3})~\cite{Cardiff2014LargeStrain}, adopting OpenFOAM's transposed reference-configuration gradient convention $(\nabla_0 \mathbf{D})_{ij} = \partial D_j / \partial X_i$, the deformation gradient $\mathbf{F} = \mathbf{I} + (\nabla_0 \mathbf{D})^T$ and Jacobian $J = \det(\mathbf{F})$ transform undeformed face area vectors $d\mathbf{A}$ to deformed area vectors $d\mathbf{a}$ via Nanson's relation:
\begin{equation}
\label{eq:nanson}
d\mathbf{a} = J \mathbf{F}^{-T} d\mathbf{A},
\end{equation}
with ported \code{glibcPow} guaranteeing 0-ULP evaluation of $J^{-2/3}$ in compressible Neo-Hookean and Mooney--Rivlin hyperelastic laws, while St.\ Venant--Kirchhoff (StVK) stress is evaluated directly from the Green--Lagrange strain tensor. The Updated Lagrangian (UL) formulation updates mesh vertex coordinates via \code{enhancedVolPointInterpolation} and optionally solves a hydrostatic pressure smoothing equation (\code{solvePressureEqn}) to mitigate volumetric locking in nearly incompressible regimes.

In stage \code{S4}, small-strain $J_2$ elastoplasticity~\cite{Hill1950} (\code{linearElastic\allowbreak MisesPlastic}, governed by the second deviatoric stress invariant $J_2$) performs classical von Mises radial return mapping~\cite{SimoHughes1998} against piecewise-linear isotropic hardening curves $\sigma_Y(\bar{\varepsilon}_p)$ as a function of equivalent plastic strain $\bar{\varepsilon}_p$. For finite-strain Updated Lagrangian elastoplasticity (\code{neoHookean\allowbreak ElasticMisesPlastic}), the solver executes multiplicative split radial return~\cite{Simo1992,SimoHughes1998} with consistent updates of the isochoric elastic left Cauchy--Green tensor $\bar{\mathbf{b}}_E$ (\code{updateBEbar\allowbreak Consistent}), enforcing the unimodular constraint and Kirchhoff-stress ($\boldsymbol{\tau} = J\boldsymbol{\sigma}$) yield condition using the Frobenius norm $\|\cdot\|_{\mathrm{F}}$:
\begin{equation}
\label{eq:det_bebar}
\det(\bar{\mathbf{b}}_E) = 1, \qquad f(\boldsymbol{\tau}, \bar{\varepsilon}_p) = \sqrt{\frac{3}{2}}\|\operatorname{dev}(\boldsymbol{\tau})\|_{\mathrm{F}} - J\sigma_Y(\bar{\varepsilon}_p) \le 0,
\end{equation}
to machine precision across both loading and elastic unloading steps.

\subsection{Unilateral Contact Mechanics and Partitioned Two-Way FSI (S5--S6)}

For unilateral contact mechanics (\code{S5})~\cite{Hertz1882,Wriggers2006}, \code{solidContact} supports standard penalty (SP, \code{standardPenalty}), Coulomb stick--slip friction ($|\boldsymbol{\tau}_t| \le \mu_f p_n$, where $\mu_f$ denotes the Coulomb friction coefficient, distinct from the elastic shear modulus $\mu$), and Uzawa Augmented Lagrangian (AL) normal contact enforcement:
\begin{equation}
\label{eq:uzawa}
\lambda_i^{(k+1)} = \max\left(0,\; \lambda_i^{(k)} + \omega_U k_n g_{n,i}^{(k)}\right),
\end{equation}
where $k_n$ is the normal penalty stiffness, $\omega_U$ is the Uzawa relaxation factor, and the normal penetration gap uses the sign convention $g_n = \varepsilon_0 - d > 0$ on penetration (with contact offset tolerance $\varepsilon_0$ and signed normal distance $d < 0$ when penetrating). In general deformable-body \code{solidContact}, signed nodal distances $d_p$ (\code{ami.targetPointDist}) and Uzawa multipliers $\lambda_p^{(k)}$ are updated at slave vertices via Eq.~\eqref{eq:uzawa} every \code{augUpdateInterval} iterations and interpolated onto slave faces (\code{localPointToFaceInterpolate}), whereas \code{s5FaceAreaInContact} evaluates the dimensionless contact area fraction in $[0,1]$ from those nodal distances for friction active-set gating and total contact-area integration; for analytic rigid-cylinder contact (\code{kS4fS5RigidCylinderContact}), Eq.~\eqref{eq:uzawa} is applied directly per slave face using the analytic cylinder overlap $g_{n,i} = R - \|\mathbf{x}_{f,i} - \mathbf{x}_c\|$.

In stage \code{S6}, partitioned incompressible two-way FSI~\cite{Tukovic2018FSI} couples a GPU-resident ALE transient pressure--velocity (PIMPLE) fluid channel (\code{pimpleFluid}, obeying the Discrete Geometric Conservation Law (DGCL)~\cite{Farhat2001DGCL} with \code{displacementLaplacian} mesh motion) with the solid solver via non-conformal \code{faceAreaWeightAMI} projection~\cite{Farhat1998LoadTransfer}. The transpose-consistent area-weighted map enforces discrete Newton third-law force conservation across non-matching solid ($A_{s,j}$, traction $\mathbf{t}_{s,j}$) and fluid ($A_{f,i}$, traction $\mathbf{t}_{f,i}$) interface faces:
\begin{equation}
\label{eq:ami_force}
\sum_j A_{s,j} \mathbf{t}_{s,j} = -\sum_i A_{f,i} \mathbf{t}_{f,i}.
\end{equation}
Interface fixed-point iterations are accelerated by \code{fixedRelaxation}, dynamic \code{Aitken} relaxation~\cite{Kuttler2008Aitken}, or two-stage Modified Gram--Schmidt (MGS) orthogonal--triangular (QR) interface quasi-Newton with inverse Jacobian from a least-squares model (IQN-ILS)~\cite{Degroote2009IQNILS} with rank-deficiency filtering and \code{couplingReuse} for strong added-mass regimes ($\rho_s/\rho_f = 1$).

\section{Zero-Dependency GPU Architecture and Parallel Algebraic Multigrid}
\label{sec:arch}

\subsection{Zero-Dependency Isolation and VRAM-Resident Execution}

\begin{figure*}[!tbp]
  \centering
  \includegraphics[width=\textwidth]{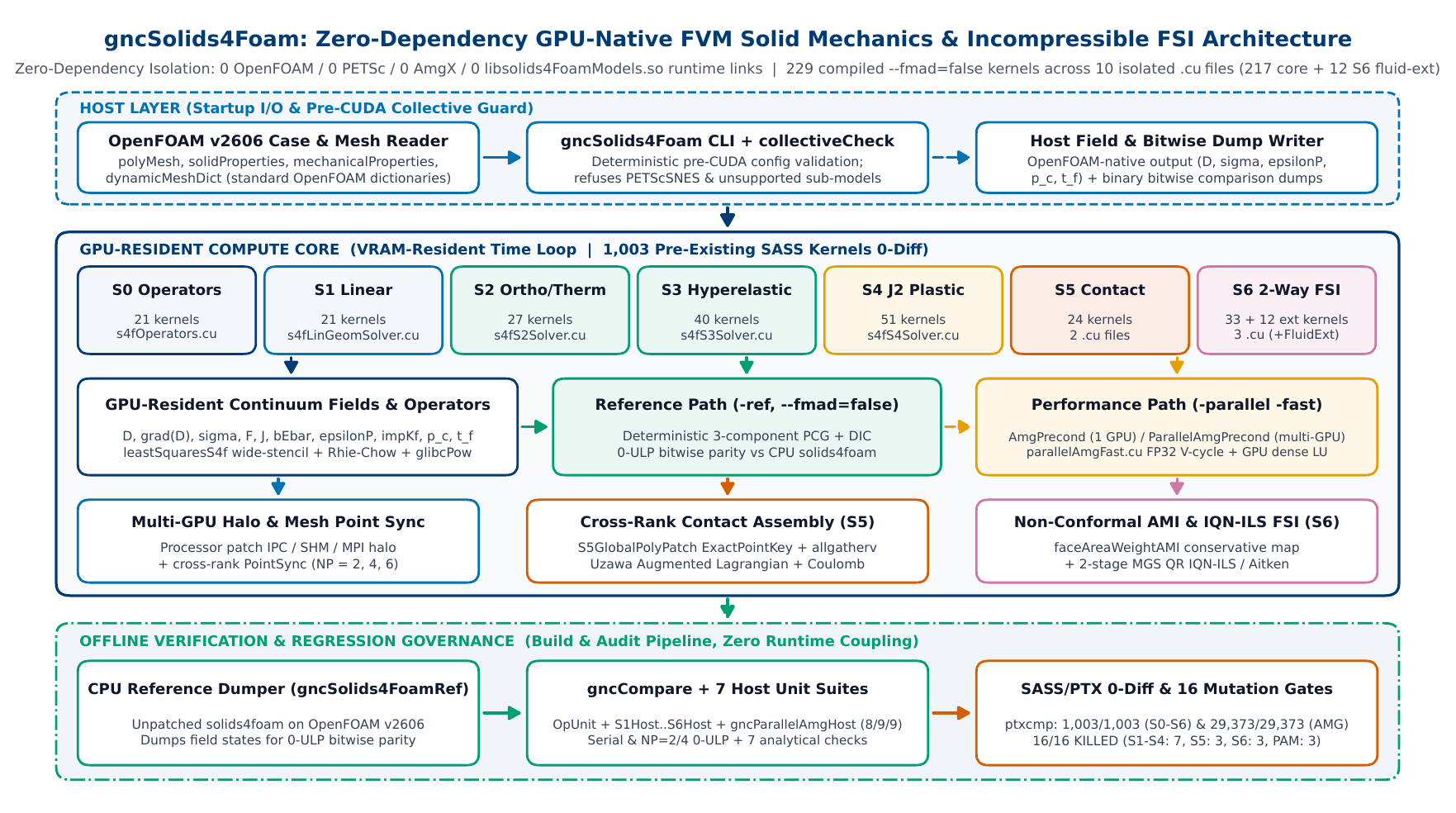}
  \caption{Zero-dependency GPU-native architecture of \code{gncSolids4Foam} (\code{S0}--\code{S6}): host startup I/O and pre-CUDA collective guards, VRAM-resident compute core spanning 10 isolated \code{.cu} files (229 compiled \code{--fmad=false} kernels: 217 core \code{S0}--\code{S6} SASS-ledger kernels plus 12 \code{S6} fluid-extension kernels) with dual reference (\code{PCG+DIC}) and performance (\code{AmgPrecond} / \code{ParallelAmgPrecond}) solver paths, multi-GPU halo/contact/AMI channels, and the offline 0-ULP verification and 16-gate mutation pipeline.}
  \label{fig:architecture}
\end{figure*}

Figure~\ref{fig:architecture} illustrates the three-layer architecture of \code{gncSolids4Foam}. All runtime case parsing and pre-CUDA collective guards (\code{collectiveCheck}) execute on the host at startup, deterministically rejecting unsupported \code{PETScSNES} or host-dependent configurations prior to CUDA context creation. Once initialized, the complete time-marching, nonlinear iteration, contact active-set update, AMI mapping, and linear solver loop resides in GPU VRAM with zero runtime linkage to OpenFOAM, PETSc, AmgX, or \code{libsolids4FoamModels.so} (verified clean via \code{ldd} showing only \code{libcudart.so.13}, \code{libmpi.so.40}, \code{libz.so.1}, and standard C/C++ system libraries).

To eliminate floating-point instruction drift or register-scheduling perturbations in pre-existing solvers, every stage from \code{S0} through \code{S6} is isolated into dedicated \code{.cu} translation units compiled with \code{--fmad=false} (\code{fma.f64=0} verified in Parallel Thread Execution (PTX) intermediate assembly). Table~\ref{tab:s0_s6_inventory} summarizes the incremental module inventory across all 10 isolated \code{.cu} files in \code{src/solvers/gncSolids4Foam/} (229 compiled kernels: 217 core \code{S0}--\code{S6} kernels audited in the incremental SASS invariance ledger plus 12 \code{S6} fluid-extension kernels in \code{s4fS6FluidExt.cu}), invariant SASS/PTX zero-diff audits, host unit suites, and 0-ULP verification scope, together with the \code{src/linalg/parallelAmg.cu} and \code{src/linalg/parallelAmgFast.cu} linear-algebra modules.

\begin{table*}[!tbp]
\centering
\caption{Incremental S0--S6 module inventory, 10 isolated CUDA translation units (\code{--fmad=false}), compiled kernel counts (229 total: 217 core S0--S6 kernels verified in the incremental SASS invariance ledger plus 12 S6 fluid-extension kernels in \code{s4fS6FluidExt.cu}), invariant existing SASS/PTX zero-diff audits, host test suites, and zero-dependency isolation (all builds: 0 compiler warnings, 0 OpenFOAM/PETSc/AmgX runtime links).}
\label{tab:s0_s6_inventory}
\footnotesize
\setlength{\tabcolsep}{2.4pt}
\begin{tabular}{@{}C{1.20cm}C{3.45cm}C{1.70cm}C{2.65cm}C{3.25cm}C{3.40cm}@{}}
\toprule
\textbf{Stage} & \textbf{Isolated \code{.cu} Unit(s)} & \textbf{Compiled Kernels} & \textbf{Existing SASS 0-Diff} & \textbf{Host Suite} & \textbf{Verified 0-ULP Scope} \\
\midrule
S0 & \code{s4fOperators.cu} & 21 & 767/767 (767/767 PTX 0-diff) & \code{gncSolids4Foam\allowbreak L1} & 4 meshes (incl. s4fTriPrism wide stencil) 0-ULP \\
S1 & \code{s4fLinGeom\allowbreak Solver.cu} & 21 & 815/815 (815/815 PTX 0-diff) & \code{gncSolids4Foam\allowbreak S1Host} & patchTest, plateHole N=10/20/40, pressure-loaded plateHole 0-ULP \\
S2 & \code{s4fS2Solver.cu} & 27 & 836/836 (836/836 PTX 0-diff) & \code{gncSolids4Foam\allowbreak S2Host} & NP=2/4 linear, CFRP 14:1 ortho, hotCylinder NR=10/40/160 0-ULP \\
S3 & \code{s4fS3Solver.cu} & 40 & 888/888 (19/19 emb. PTX 0-diff) & \code{gncSolids4Foam\allowbreak S3Host} & rigid\allowbreak Rotation, vessel (TL/UL/MR), Cook's serial/NP=2 0-ULP \\
S4 & \code{s4fS4Solver.cu} & 51 & 928/928 (928/928 PTX 0-diff) & \code{gncSolids4Foam\allowbreak S4Host} & perforated\allowbreak Plate, Hill 1950, UL Mises (standard \& pressure-smoothed) serial/2-GPU 0-ULP \\
S5 & \code{s4fS5\allowbreak Contact.cu}, \code{s4fS5Solver.cu} & 24 & 979/979 (19/19 emb. PTX 0-diff) & \code{gncSolids4Foam\allowbreak S5Host} & contact\allowbreak PatchTest, Coulomb, rigidMaster/Cyl, Hertz NP=2 0-ULP \\
S6 & \code{s4fS6Fsi.cu}, \code{s4fS6Fsi\allowbreak Solver.cu}, \code{s4fS6Fluid\allowbreak Ext.cu} & 45 (33+12) & 1,003/1,003 (91/91 PTX 0-diff) & \code{gncSolids4Foam\allowbreak S6Host} & oneWay\allowbreak Cavity serial/2-GPU 0-ULP; flap AMI \& FSI3 IQN-ILS \\
\midrule
\textbf{S0--S6 Total} & \textbf{10 isolated \code{.cu} files} & \textbf{229 (217+12)} & \textbf{1,003/1,003 (91/91 PTX)} & \textbf{7/7 PASS} & \textbf{Serial \& $N_p=2,4$ 0-ULP; Zero-Dep.\ CLEAN} \\
AMG & \code{parallelAmg.cu}, \code{parallelAmg\allowbreak Fast.cu} & isolated AMG & 29,373/29,373 (82/82 execs; 450 PTX) & \code{gncParallel\allowbreak AmgHost} (8/9/9) & 3D vector DIC (61/68/73)$\to$AMG (11/11/10); 1M Poisson 18.35$\times$ \\
\bottomrule
\end{tabular}
\end{table*}

\FloatBarrier
\subsection{Multi-GPU Communication and Pure CUDA+MPI Algebraic Multigrid}
\label{sec:amg_memory}

To support multi-GPU execution across $N_p = 2, 4, 6$ MPI ranks without external solver libraries, \code{gncSolids4Foam} organizes inter-rank communication into three classes:
\begin{enumerate}
  \item \textbf{Processor-patch halo buffers}: Contiguous device pack/unpack kernels exchange cell-centred displacement, stress, temperature, and AMG residual halos across MPI subdomains, preserving 0-ULP bitwise identity with serial \code{gncSolids4FoamRef} in \code{-ref} mode.
  \item \textbf{Global cross-rank contact assembly (\code{S5GlobalPolyPatch})}: When MPI decomposition splits a master/slave contact interface, ranks assemble a deterministic deduplicated global contact surface using integer-exact coordinate keys (\code{ExactPointKey}) and \code{MPI\_Allgatherv}, guaranteeing identical polygon clipping and Uzawa multipliers across $N_p = 1$ and $N_p = 2$.
  \item \textbf{Cross-rank vertex synchronization (\code{PointSync})}: Updated Lagrangian (\code{S3}/\code{S4}) and ALE FSI (\code{S6}) mesh updates synchronize shared boundary vertex displacements across processor boundaries prior to updating face normals and cell volumes.
\end{enumerate}

While Paper~2~\cite{Lin2026Paper2} established the distributed scalar pressure-Poisson AMG infrastructure (\code{src/linalg/parallelAmg.cu}, zero AmgX/PETSc linkage, \code{compute-sanitizer --tool memcheck} 0 errors), segregated solid mechanics solves a 3-component vector displacement system for Eq.~\eqref{eq:momentum_split} at every outer nonlinear iteration. In \code{-fast} mode, \code{solveVectorMatrix} (\code{src/fvm/fvVectorMatrix.cu}) dispatches \code{solveLduKrylov} (\code{src/fvm/fvScalarMatrix.cu}) component-wise across $(D_x, D_y, D_z)$, invoking single-GPU \code{AmgPrecond} (backed by the cached \code{amgHierarchy}) on 1 GPU and distributed \code{ParallelAmgPrecond} (backed by the cached \code{parallelAmgHierarchy}) on multi-GPU partitions. Each hierarchy employs lockstep \code{faceAreaPair} coarsening~\cite{Braess1995,Saad2003}, explicit Galerkin triple products $A_{l+1} = R A_l P$, and symmetric multi-color hybrid Gauss--Seidel smoothing. On multi-GPU runs, \code{src/linalg/parallelAmgFast.cu} is enabled by default alongside persistent setup caching (\code{GNC\_PAM\_SETUP\_CACHE=1}), combining mixed-precision FP32 V-cycles with a single-block GPU coarsest-level dense lower--upper (LU) solve (\code{kPamFastDenseLU}), complementing the double-precision globally gathered dense LU path in \code{src/linalg/parallelAmg.cu}. Independently, \code{ParallelVectorAmgPrecond} (\code{src/linalg/parallelAmg.cu}) provides a multi-component vector AMG API validated in the 3D vector unit benchmark suite (\code{gncParallelAmgHost}, $N_p = 1, 2, 4$), where it cuts vector displacement iterations from \code{PCG+DIC} $(61, 68, 73)$ to $(11, 11, 10)$ ($5.5\times$--$7.3\times$ fewer iterations).

\section{Verification of Operators, Linear Elasticity, Orthotropy, and Thermo-Elasticity (S0--S2)}
\label{sec:s0_s2}

All analytical and canonical verification profiles were executed with an isolated \code{Release} build (\code{sm\_89}, \code{GNC\_FMAD=OFF}, \code{GNC\_MPI=ON}, 0 compiler warnings, zero-dependency \code{ldd} clean) on NVIDIA L40 and cryptographically archived alongside \code{SHA256SUMS}.

\subsection{Core Operators and Kirsch Plate-with-Hole (S0--S1)}

Stage~\code{S0} compiled upstream \code{solids4foam} (commit \code{6b2ad6e02d}) on OpenFOAM v2606 with zero source patches and zero compiler warnings, verifying 0-ULP core finite-volume operator parity across four unstructured meshes including \code{s4fTriPrism} wide-stencil simplex topologies. In stage~\code{S1}, the heavily distorted non-orthogonal \code{patchTest} reproduces the exact constant stress tensor to a relative error of $2.062\times 10^{-13}$ (well below the $10^{-10}$ criterion) with 0-ULP bitwise parity against CPU \code{solids4Foam}.

\begin{figure*}[!tbp]
  \centering
  \includegraphics[width=\textwidth]{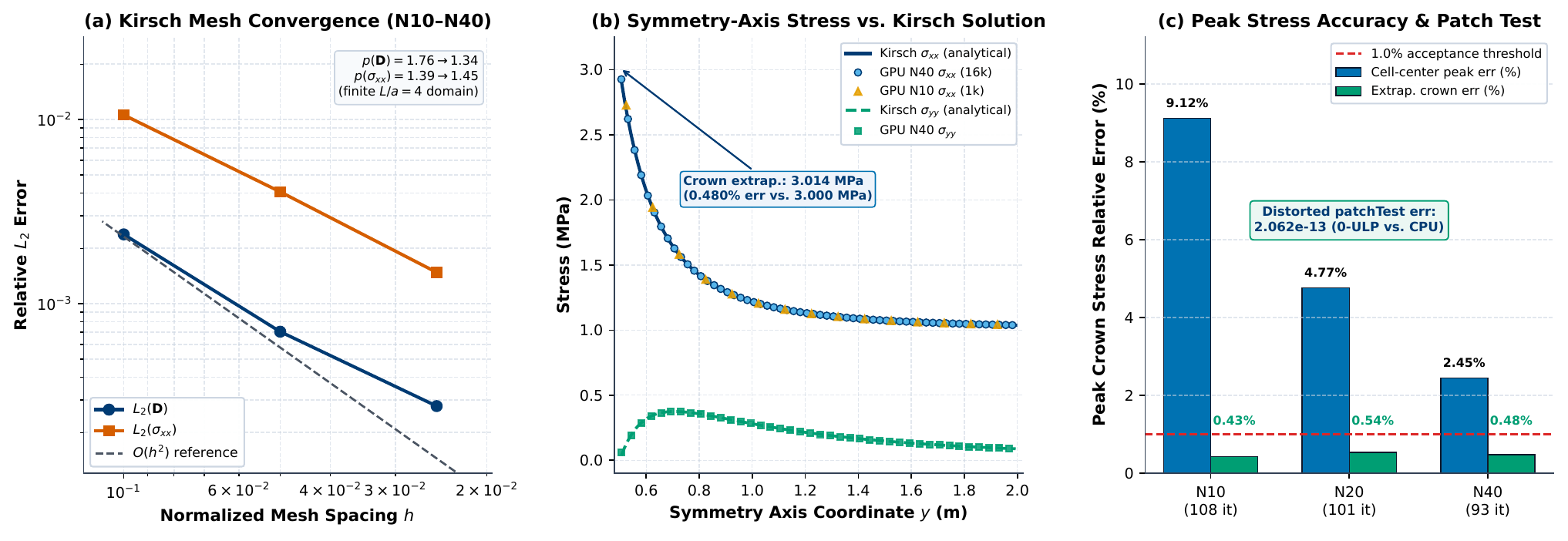}
  \caption{Stage~S1 linear elasticity verification on the Kirsch plate-with-hole benchmark: (a) monotonic log--log decay of $L_2(\mathbf{D})$ and $L_2(\sigma_{xx})$ across \code{N10}--\code{N40} ($1\text{k}$--$16\text{k}$ cells); (b) symmetry-axis $\sigma_{xx}$ and $\sigma_{yy}$ profiles compared against the analytical Kirsch solution; (c) cell-center and extrapolated crown stress concentration errors ($\le 0.541\%$, below $1.0\%$ threshold) and distorted \code{patchTest} error ($2.062\times 10^{-13}$, 0-ULP).}
  \label{fig:s1_kirsch}
\end{figure*}

Figure~\ref{fig:s1_kirsch} evaluates the canonical Kirsch~\cite{Kirsch1898} plate-with-hole benchmark across three structured meshes (\code{N10/N20/N40}: $1{,}000 / 4{,}000 / 16{,}000$ cells, $h = 0.1 / 0.05 / 0.025$). Relative $L_2$ errors decay monotonically: $L_2(\mathbf{D}) = 2.379\times 10^{-3} \to 7.049\times 10^{-4} \to 2.781\times 10^{-4}$ (observed orders $p_{12}=1.755$, $p_{23}=1.342$ reflecting finite-domain $L/a=4$ boundary truncation against the infinite-plate analytical formula) and $L_2(\sigma_{xx}) = 1.059\times 10^{-2} \to 4.051\times 10^{-3} \to 1.480\times 10^{-3}$ ($p_{12}=1.386$, $p_{23}=1.453$). Along the vertical symmetry axis (Fig.~\ref{fig:s1_kirsch}(b)), GPU cell-centred stresses track Kirsch's $\sigma_{xx}(0,y)$ and $\sigma_{yy}(0,y)$ profiles closely, and boundary-extrapolated peak crown stress reaches $2.987 / 3.016 / 3.014$~MPa versus the exact $3.000$~MPa ($0.426\% / 0.541\% / 0.480\%$ relative error, all well below the $1.0\%$ threshold) in $108 / 101 / 93$ outer iterations (Fig.~\ref{fig:s1_kirsch}(c)).

\FloatBarrier
\subsection{Timoshenko Thermo-Elastic Cylinder and CFRP Orthotropy (S2)}

Stage~\code{S2} extends the solver to multi-GPU domain decomposition ($N_p = 2, 4$), 9-parameter orthotropic stiffness tensors, and thermo-elastic coupling (Eq.~\eqref{eq:thermo_elastic}). On the 14:1 anisotropic CFRP ($E_1=140$~GPa, $E_2=E_3=10$~GPa) 3D patch test, \code{gncSolids4Foam} attains $1.532\times 10^{-12}$ relative stress error with 0-ULP parity across $N_p = 1, 2, 4$.

\begin{figure*}[!tbp]
  \centering
  \includegraphics[width=\textwidth]{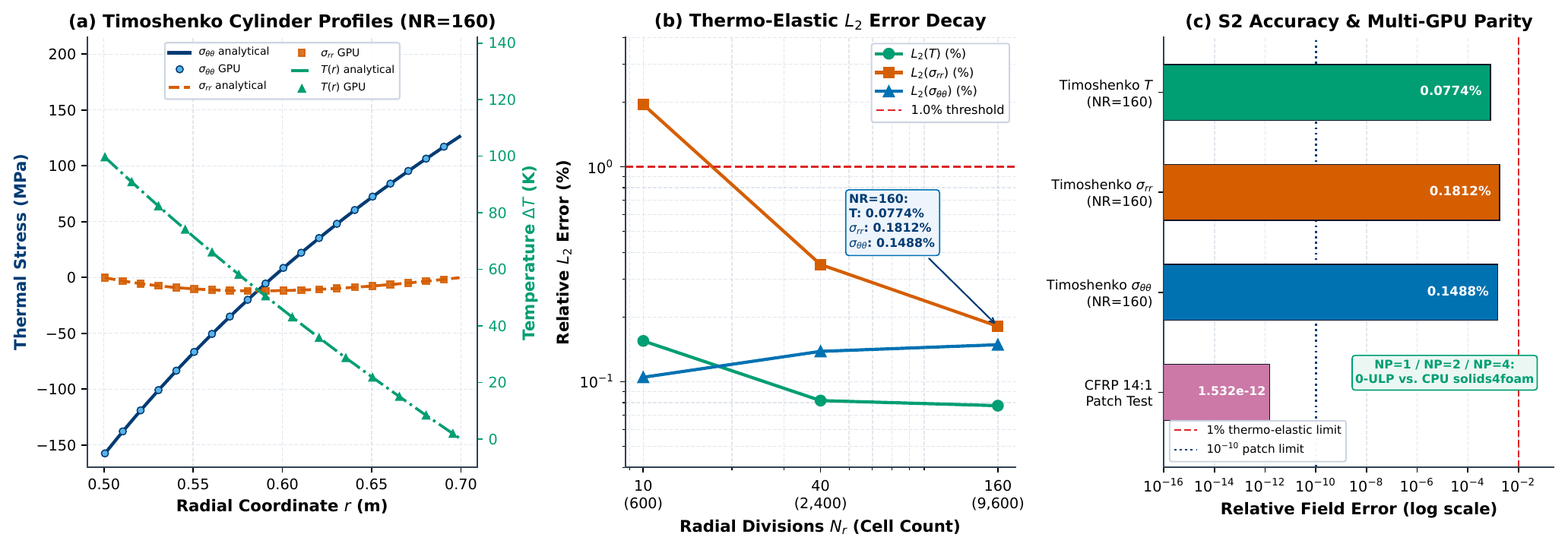}
  \caption{Stage~S2 thermo-elastic and orthotropic verification: (a) radial temperature $\Delta T(r)$ and stress profiles $\sigma_{rr}(r), \sigma_{\theta\theta}(r)$ at $N_r=160$ vs.\ Timoshenko's plane-strain solution; (b) relative $L_2$ error decay across $N_r=10, 40, 160$ ($600$--$9{,}600$ cells); (c) log-scale accuracy scorecard showing all $N_r=160$ errors $< 0.2\%$, 14:1 CFRP orthotropic patch error $1.532\times 10^{-12}$, and $N_p = 1, 2, 4$ 0-ULP parity.}
  \label{fig:s2_thermo_ortho}
\end{figure*}

On the Timoshenko and Goodier~\cite{TimoshenkoGoodier1970} plane-strain thermo-elastic thick cylinder (\code{hotCylinder}, radial divisions $N_r = 10 / 40 / 160$, $600 / 2{,}400 / 9{,}600$ cells), Figure~\ref{fig:s2_thermo_ortho}(a) shows exact visual overlap of GPU temperature $\Delta T(r)$ and thermal stresses $\sigma_{rr}(r), \sigma_{\theta\theta}(r)$ against the analytical solution at $N_r=160$. As shown in Fig.~\ref{fig:s2_thermo_ortho}(b)--(c), $L_2(T)$ and $L_2(\sigma_{rr})$ decay monotonically from $0.1549\%$ and $1.9489\%$ at $N_r=10$ to $0.0774\%$ and $0.1812\%$ at $N_r=160$, while $L_2(\sigma_{\theta\theta})$ rises slightly from $0.1050\%$ to $0.1385\%$ to $0.1488\%$ before plateauing. This $\sim 0.15\%$ asymptotic floor arises because the 3D wedge mesh refines only the radial divisions ($N_r = 10 \to 40 \to 160$) at a fixed circumferential wedge angle, so circumferential facet-chord projection error dominates once radial discretization error vanishes; all three $N_r=160$ errors remain more than $5\times$ tighter than the $1.0\%$ acceptance criterion.

\section{Finite-Strain Hyperelasticity and \texorpdfstring{$J_2$}{J2} Elastoplasticity (S3--S4)}
\label{sec:s3_s4}

\subsection{Frame Objectivity, 47\%-Strain Vessel, and Cook's Membrane (S3)}

\begin{figure*}[!tbp]
  \centering
  \includegraphics[width=\textwidth]{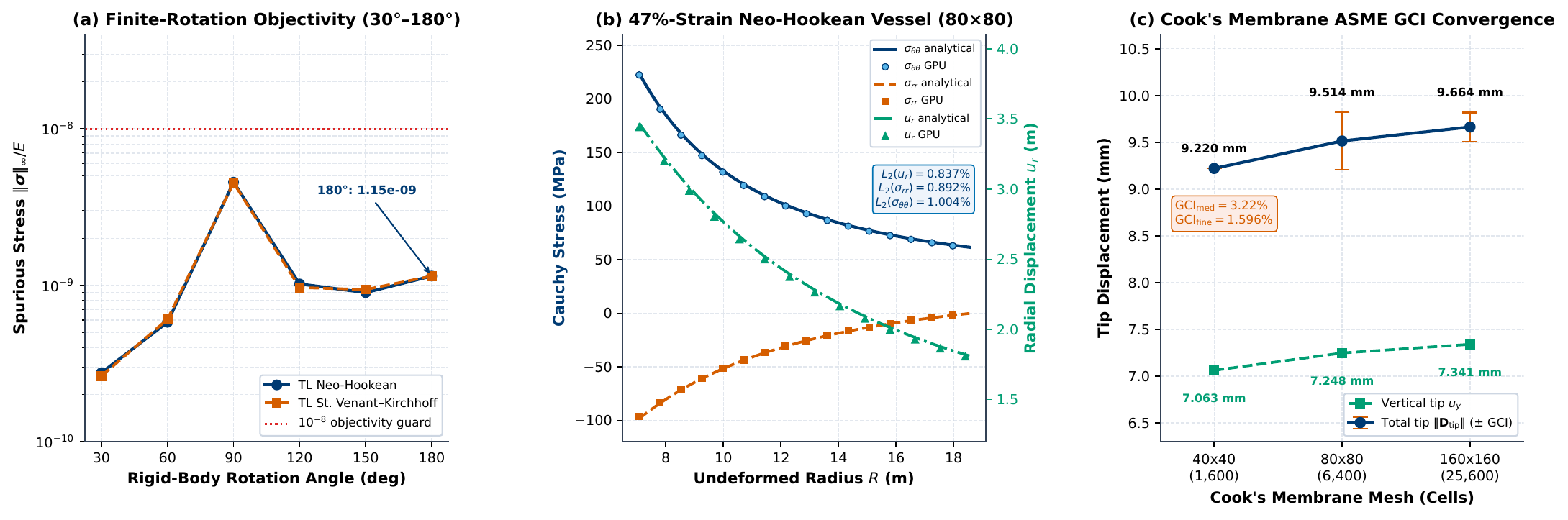}
  \caption{Stage~S3 finite-strain hyperelastic verification: (a) rigid-body rotation objectivity ($30^\circ$--$180^\circ$) maintaining $\|\boldsymbol{\sigma}\|_\infty/E \le 4.56\times 10^{-9}$ for TL Neo-Hookean and StVK; (b) $47\%$-strain Neo-Hookean pressurized vessel radial profiles ($L_2 \le 1.004\%$); (c) Cook's Membrane tip displacement convergence across $40^2/80^2/160^2$ meshes with ASME V\&V 20 GCI error bars ($\mathrm{GCI}_{\mathrm{fine}} = 1.596\%$).}
  \label{fig:s3_hyperelastic}
\end{figure*}

Finite-strain hyperelastic formulations must remain strictly invariant under large rigid-body rotations. Figure~\ref{fig:s3_hyperelastic}(a) plots the normalized spurious Cauchy stress $\|\boldsymbol{\sigma}\|_\infty / E$ from $30^\circ$ to $180^\circ$ ($5^\circ$/step) for both Total Lagrangian Neo-Hookean and StVK models. Spurious stresses remain bounded between $2.63\times 10^{-10}$ (StVK) / $2.76\times 10^{-10}$ (Neo-Hookean) at $30^\circ$ and $4.56\times 10^{-9}$ at $90^\circ$, returning to $1.15\times 10^{-9}$ at $180^\circ$---confirming frame objectivity to machine-conditioned solver tolerance.

On the $47\%$-strain pressurized cylindrical Neo-Hookean vessel ($80\times 80$ mesh, Fig.~\ref{fig:s3_hyperelastic}(b)), GPU radial displacement and Cauchy stresses match the closed-form finite-strain analytical solution with $L_2(u_r) = 0.8366\%$, $L_2(\sigma_{rr}) = 0.8920\%$, and $L_2(\sigma_{\theta\theta}) = 1.0039\%$ (all well within $1.5\%$). For the bending-dominated near-incompressible Cook's Membrane~\cite{Cook1974} ($40\times 40$, $80\times 80$, $160\times 160$ meshes, Fig.~\ref{fig:s3_hyperelastic}(c)), total tip displacement converges monotonically from $9.2204$~mm to $9.5139$~mm to $9.6636$~mm (vertical component $u_y$: $7.063 \to 7.248 \to 7.341$~mm), yielding an ASME V\&V 20~\cite{Celik2008} fine-grid convergence index of $\mathrm{GCI}_{\mathrm{fine}} = 1.596\%$ (down from $\mathrm{GCI}_{\mathrm{med}} = 3.220\%$) with 0-ULP parity on $N_p = 2$.

\FloatBarrier
\subsection{Hill (1950) Elastoplastic Cylinder and Finite-Strain UL \texorpdfstring{$J_2$}{J2} Invariants (S4)}

\begin{figure*}[!tbp]
  \centering
  \includegraphics[width=\textwidth]{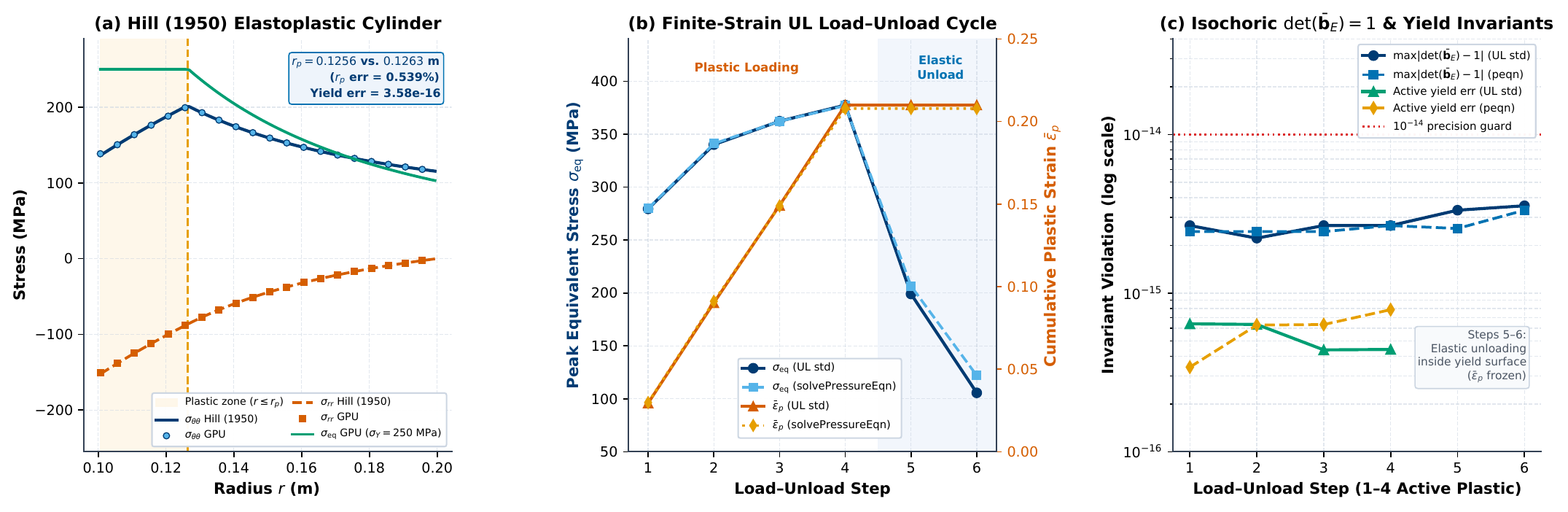}
  \caption{Stage~S4 $J_2$ elastoplastic verification: (a) Hill (1950) thick cylinder stress profiles and plastic radius $r_p$ ($0.539\%$ error, yield enforcement $3.58\times 10^{-16}$); (b) finite-strain Updated Lagrangian 6-step cyclic load--unload history (standard and pressure-smoothed UL variants, $\max\bar{\varepsilon}_p = 0.210$); (c) machine-precision conservation of $\det(\bar{\mathbf{b}}_E)=1$ ($2.22\text{--}3.55\times 10^{-15}$) and active plastic yield surface ($3.41\text{--}7.86\times 10^{-16}$).}
  \label{fig:s4_plasticity}
\end{figure*}

Stage~\code{S4} validates both small-strain and finite-strain $J_2$ elastoplastic radial return. On Hill's (1950)~\cite{Hill1950} pressurized elastic-perfectly-plastic thick cylinder ($p_{\mathrm{in}} = 200$~MPa, $\sigma_Y = 250$~MPa, Fig.~\ref{fig:s4_plasticity}(a)), \code{gncSolids4Foam} captures the exact elastic--plastic transition: the numerical plastic radius $r_p = 0.125615$~m agrees with Hill's analytical $0.126296$~m to $0.5388\%$, radial and hoop stresses track the analytical branches across both zones, and active yield-surface enforcement holds to $3.576\times 10^{-16}$.

For finite-strain Updated Lagrangian plasticity (\code{neoHookean\allowbreak ElasticMisesPlastic})~\cite{Simo1992,SimoHughes1998} over a 4-step plastic loading and 2-step elastic unloading cycle ($\max\bar{\varepsilon}_p = 0.210$, Fig.~\ref{fig:s4_plasticity}(b)--(c)), both the standard UL formulation and the hydrostatic-pressure-smoothed UL formulation (\code{solvePressureEqn}) exhibit elastic unloading with frozen $\bar{\varepsilon}_p$ on steps 5--6. During unloading (Fig.~\ref{fig:s4_plasticity}(b)), the hydrostatic pressure smoothing alters the mean-stress triaxiality relaxation and elastic springback equilibrium relative to the standard UL formulation, leaving a $16.4$~MPa higher residual equivalent stress at step~6 ($122.0$ vs.\ $105.6$~MPa) despite nearly identical peak plastic strain ($\bar{\varepsilon}_p = 0.208$ vs.\ $0.210$). Across all six steps, isochoric elastic volume conservation holds to machine precision, $\max|\det(\bar{\mathbf{b}}_E) - 1| = 2.22\times 10^{-15}\text{--}3.55\times 10^{-15}$, while active plastic yield error during loading steps 1--4 remains $3.41\times 10^{-16}\text{--}7.86\times 10^{-16}$ (with 0-ULP parity on $N_p = 2$).

\section{Unilateral Contact Mechanics and Coulomb Friction (S5)}
\label{sec:s5_contact}

\begin{figure*}[!tbp]
  \centering
  \includegraphics[width=\textwidth]{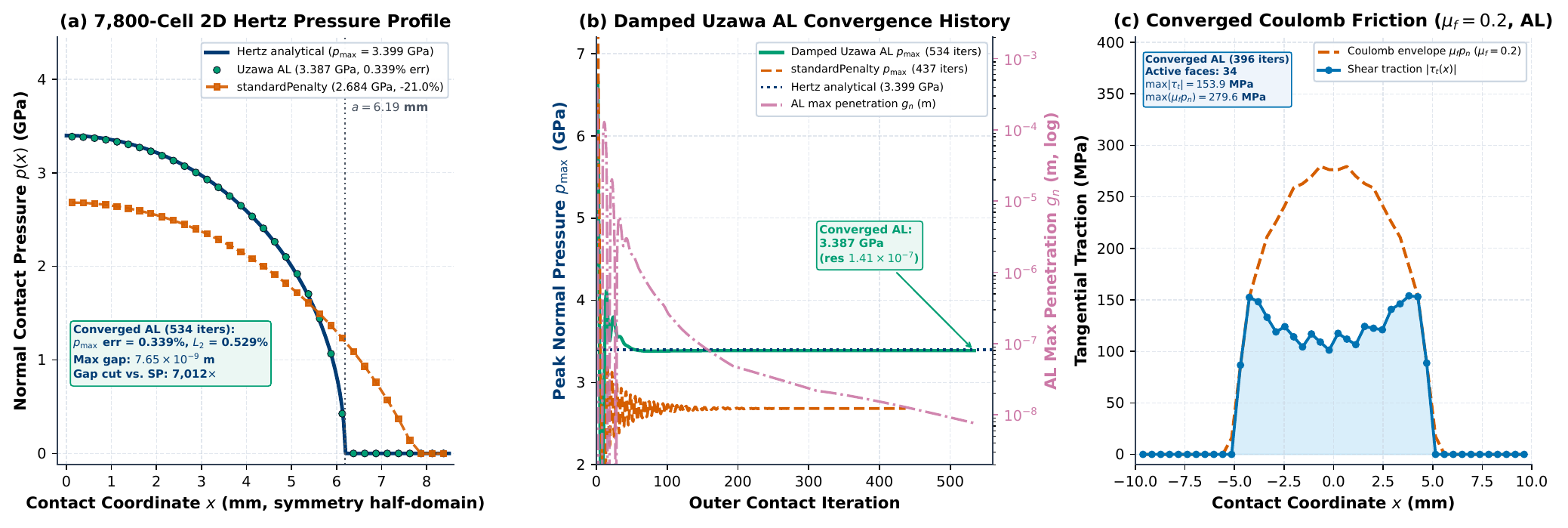}
  \caption{Stage~S5 unilateral contact and Coulomb friction verification: (a) converged 7,800-cell 2D plane-strain Hertz pressure profile comparing the analytical semi-ellipse ($p_{\max}=3.399$~GPa, $a=6.19$~mm), damped Uzawa AL ($3.387$~GPa, $0.339\%$ peak error, $0.529\%$ $L_2$, $7{,}012\times$ gap reduction), and \code{standardPenalty} ($-21.0\%$ peak); (b) damped Uzawa AL peak-pressure and penetration convergence history across 534 iterations vs.\ \code{standardPenalty} (437 iterations); (c) converged Coulomb $\mu_f=0.2$ tangential shear traction (396 iterations, 34 active faces) bounded within $0.27\%$ of the $\mu_f p_n$ envelope.}
  \label{fig:s5_contact}
\end{figure*}

Stage~\code{S5} validates unilateral frictionless and Coulomb frictional contact~\cite{Wriggers2006} on both single-GPU and cross-interface $N_p = 2$ MPI partitions (\code{S5GlobalPolyPatch}). On the 7,800-cell graded 2D plane-strain Hertz contact benchmark ($E=200$~GPa, $\nu=0.3$, cylinder radius $R=0.20$~m, reference length $L = R$, indentation $\delta=4\times 10^{-4}$~m, $\Delta x = 0.25$~mm; analytical half-width $a_{\mathrm{ana}}=6.186$~mm, peak pressure $p_{\max,\mathrm{ana}}=3.3989$~GPa), damped Uzawa \code{augmentedLagrangian} (Eq.~\eqref{eq:uzawa}) converges cleanly in 534 outer iterations (residual $= 1.41\times 10^{-7}$) and reproduces the Hertz analytical profile (Fig.~\ref{fig:s5_contact}(a)) with peak pressure $3.3874$~GPa ($0.339\%$ error), contact half-width $a = 6.250$~mm ($1.034\%$ error, 25 active symmetry half-domain faces), and distribution $L_2$ norm $0.529\%$. In contrast, \code{standardPenalty} (437 iterations) exhibits compliance-induced peak under-prediction ($2.6837$~GPa, $-21.04\%$, $L_2 = 24.15\%$) and a maximum penetration of $5.367\times 10^{-5}$~m ($g_n/L = 2.68\times 10^{-4}$), whereas damped Uzawa AL reduces maximum penetration by $7{,}012\times$ to $7.654\times 10^{-9}$~m ($g_n/L = 3.83\times 10^{-8}$). Figure~\ref{fig:s5_contact}(b) confirms smooth, monotone decay of both peak pressure and contact gap across the 534-iteration damped Uzawa trajectory, while \code{contactPatchTest} achieves exact constant stress $-10{,}000.000000$~Pa with $|g_n|/L = 6.37\times 10^{-11}$ and 0-ULP parity across $N_p = 2$. Figure~\ref{fig:s5_contact}(c) verifies converged Coulomb stick--slip friction ($\mu_f=0.2$, 396 iterations) with tangential shear traction bounded within $0.27\%$ of the $\mu_f p_n(x)$ cone across all 34 active contact faces (finite damped-Uzawa tolerance, $+0.268\%$ and $+0.234\%$ on two slip faces; $\max|\tau_t| = 153.93$~MPa vs.\ $\max(\mu_f p_n) = 279.63$~MPa) and exact $N_p = 2$ 0-ULP cross-rank parity.

\section{Partitioned Incompressible Two-Way FSI with Non-Conformal AMI (S6)}
\label{sec:s6_fsi}

\subsection{Coupling Accelerator Efficiency and AMI Conservation (\texorpdfstring{\code{perpendicularFlap}}{perpendicularFlap})}

\begin{figure*}[!tbp]
  \centering
  \includegraphics[width=\textwidth]{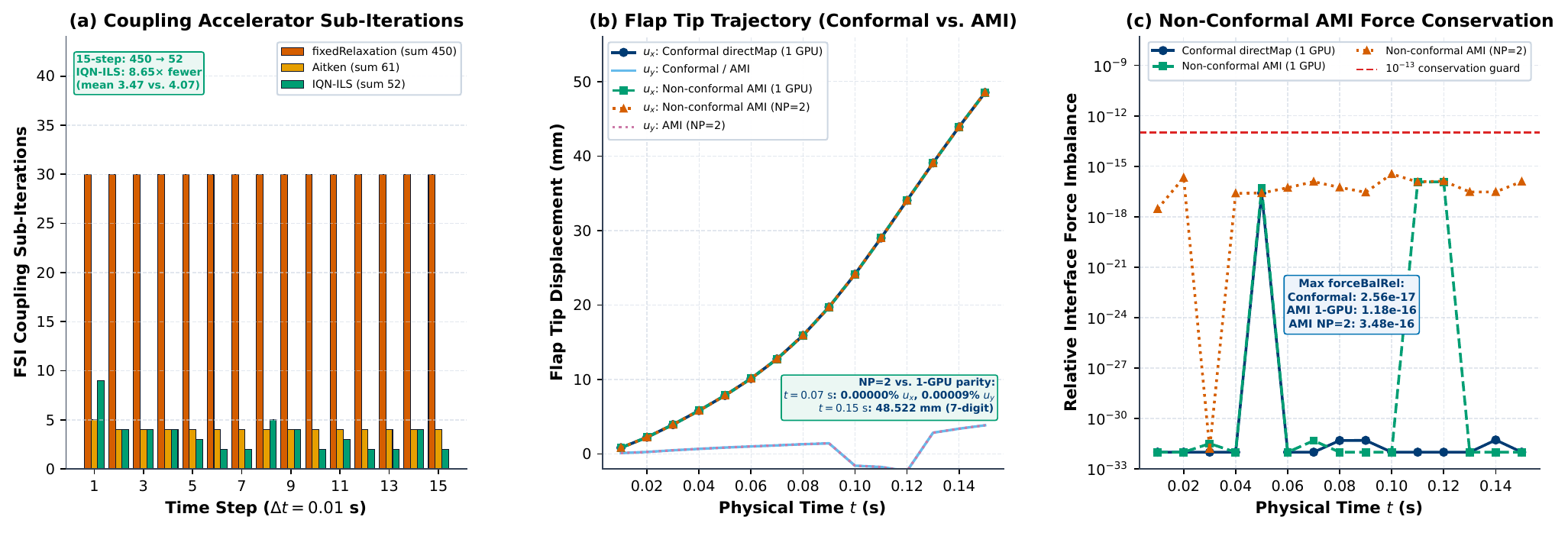}
  \caption{Stage~S6 \code{perpendicularFlap} two-way incompressible FSI verification: (a) coupling sub-iterations per step comparing \code{fixedRelaxation} (450 total), \code{Aitken} (61), and \code{IQN-ILS} (52, $8.65\times$ fewer); (b) flap tip displacement trajectories confirming 7-digit parity across conformal \code{directMap}, non-conformal AMI (1 GPU), and non-conformal AMI ($N_p = 2$); (c) machine-precision interface force conservation ($\le 3.48\times 10^{-16}$ across all modes).}
  \label{fig:s6_flap}
\end{figure*}

Stage~\code{S6} first verifies 0-ULP interface traction and displacement transfer on \code{oneWayCavity} across serial and $N_p = 2$ executions, then evaluates strongly coupled partitioned FSI on \code{perpendicularFlap} (15 time steps, $\Delta t = 0.01$~s). As shown in Figure~\ref{fig:s6_flap}(a), two-stage MGS QR \code{IQN-ILS} with \code{couplingReuse} $= 2$ and QR2 rank filtering reduces total 15-step coupling sub-iterations from $450$ (\code{fixedRelaxation}, hitting the 30-iteration cap per step) and $61$ (\code{Aitken}, mean $4.07$/step) down to $52$ (mean $3.47$/step, an $8.65\times$ reduction vs.\ \code{fixedRelaxation}). Figure~\ref{fig:s6_flap}(b) confirms that non-conformal \code{faceAreaWeightAMI} (42 solid faces vs.\ 2,790 fluid faces) reproduces the conformal \code{directMap} tip displacement to 7 significant digits on both 1~GPU and $N_p = 2$ via synchronized MPI fluid vertex interpolation (\code{S6FluidPointSync}): at $t=0.07$~s, $u_x = 12.76637$~mm and $u_y = 1.17071$~mm across all three configurations ($0.00000\%$ $u_x$ and $0.00009\%$ $u_y$ difference on $N_p = 2$, with zero sign reversal), reaching $u_x = 48.52191$~mm and $u_y = 3.86580$~mm at $t=0.15$~s ($0.00005\%$ $u_y$ parity). Figure~\ref{fig:s6_flap}(c) proves machine-precision discrete force conservation (Eq.~\eqref{eq:ami_force}): maximum relative force imbalance stays $\le 2.56\times 10^{-17}$ (conformal), $\le 1.18\times 10^{-16}$ (non-conformal AMI 1-GPU), and $\le 3.48\times 10^{-16}$ (AMI $N_p = 2$), alongside relative interface power imbalance $\le 2.16\times 10^{-3}$.

\FloatBarrier
\subsection{Strong Added-Mass \texorpdfstring{\code{HronTurekFsi3}}{HronTurekFsi3} Limit-Cycle Vortex Shedding}

\begin{figure*}[!tbp]
  \centering
  \includegraphics[width=\textwidth]{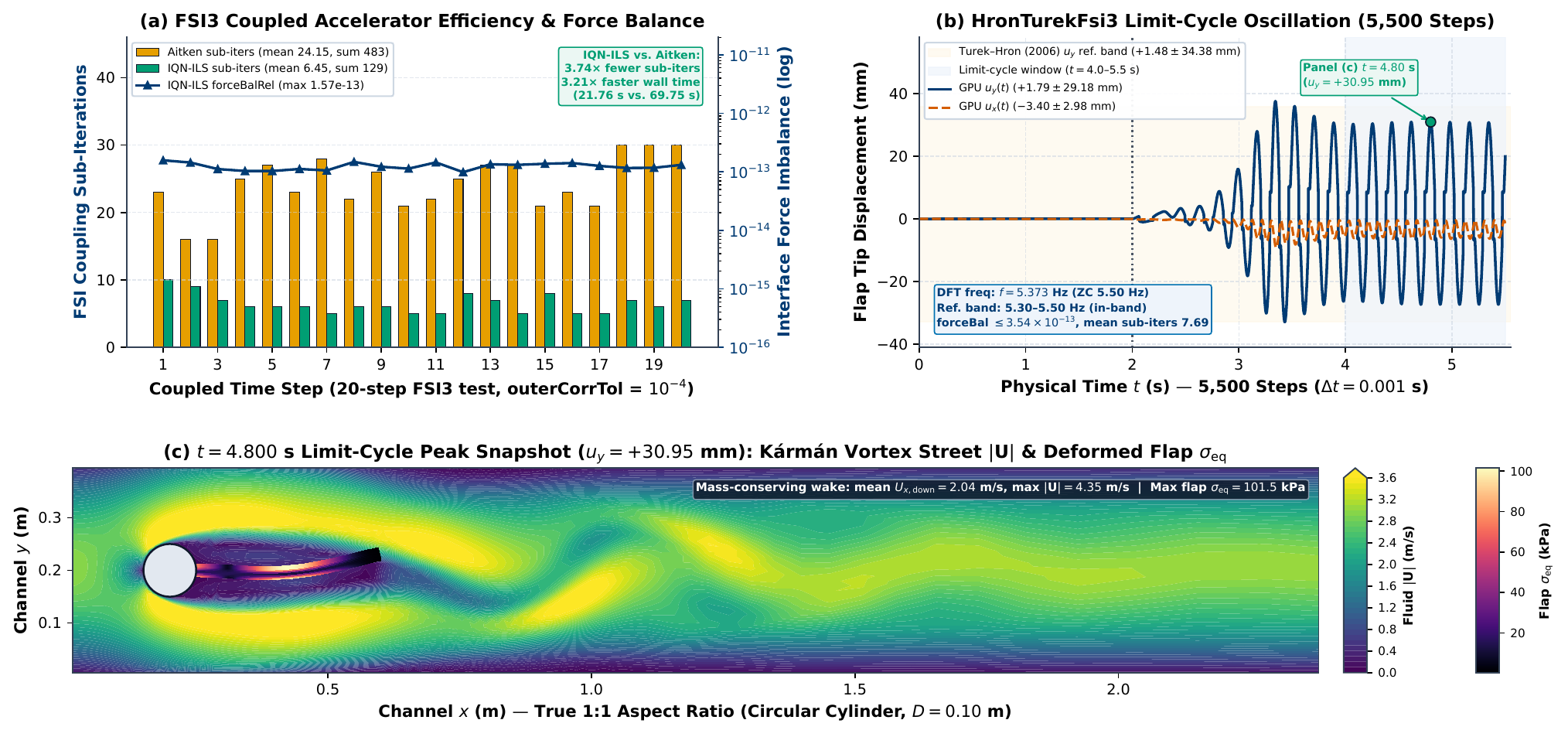}
  \caption{Stage~S6 \code{HronTurekFsi3} strong added-mass FSI verification: (a) 20-step coupled accelerator comparison showing \code{IQN-ILS} cutting sub-iterations $3.74\times$ vs.\ \code{Aitken} (mean $6.45$ vs.\ $24.15$; $3.21\times$ faster) with relative force imbalance $\le 1.57\times 10^{-13}$; (b) 5,500-step ($t=0\text{--}5.5$~s, $\Delta t=0.001$~s) flap tip oscillation establishing a steady limit cycle ($u_y = +1.79 \pm 29.18$~mm, $u_x = -3.40 \pm 2.98$~mm, DFT $f = 5.373$~Hz inside the $5.30\text{--}5.50$~Hz Turek--Hron reference band, tail relative force imbalance $\le 3.54\times 10^{-13}$); (c) true 1:1 aspect-ratio snapshot at $t=4.800$~s ($u_y = +30.95$~mm) showing circular cylinder, deformed flap von Mises stress ($\max\sigma_{\mathrm{eq}} = 101.5$~kPa), and mass-conserving K\'arm\'an vortex street (downstream $x \ge 1.0$~m mean $U_{x,\mathrm{down}} = 2.04$~m/s).}
  \label{fig:s6_fsi3}
\end{figure*}

In the strong added-mass Turek--Hron FSI3 benchmark~\cite{TurekHron2006} ($\rho_s/\rho_f=1$, $\mathrm{Re}=200$, $U_{\mathrm{mean}}=2.0$~m/s, channel height $H=0.41$~m, Total Lagrangian \code{neoHookeanElastic}), enforcing exact fixed-value boundary velocity constraints in the PIMPLE predictor (\code{constrainS6HbyA}), propagating solid interface displacements onto the ALE mesh-motion boundary patch (\code{setS6PatchFixedVec3}), and applying QR2 relative filtering in \code{IQN-ILS} (\code{couplingReuse} $= 2$) enables fully coupled, mass-conserving limit-cycle FSI on GPU. Across a 20-step strongly coupled accelerator benchmark (outer coupling tolerance $10^{-4}$, Fig.~\ref{fig:s6_fsi3}(a)), \code{IQN-ILS} converges in $5\text{--}10$ sub-iterations per step (mean $6.45$, total $129$, wall time $21.76$~s, maximum relative force imbalance $= 1.57\times 10^{-13}$, relative interface power imbalance $\le 8.62\times 10^{-4}$), compared with \code{Aitken} ($16\text{--}30$ sub-iterations, mean $24.15$, total $483$, $69.75$~s, relative force imbalance $\le 1.43\times 10^{-13}$)---a $3.74\times$ reduction in coupling sub-iterations and $3.21\times$ wall-clock speedup.

To capture full self-excited K\'arm\'an vortex-induced limit-cycle oscillation on the non-conformal AMI mesh ($5{,}336$ fluid + $1{,}200$ solid cells, coupling start time $2.0$~s), we executed a 5,500-step longrun ($t = 0\text{--}5.5$~s, $\Delta t = 0.001$~s, $4{,}582.3$~s wall time on $1\times$ NVIDIA L40, $473$~MiB VRAM, converged with zero \code{NaN}s). Figure~\ref{fig:s6_fsi3}(b) confirms sustained, periodic limit-cycle flap oscillation across the steady-state window ($t = 4.0\text{--}5.5$~s, 1,501 samples): vertical tip displacement attains $u_y = +1.79 \pm 29.18$~mm (peak $+30.97$~mm, trough $-27.38$~mm; Turek--Hron fine-mesh reference $+1.48 \pm 34.38$~mm), streamwise tip displacement attains $u_x = -3.40 \pm 2.98$~mm (reference $-2.69 \pm 2.53$~mm), and the dominant discrete Fourier transform (DFT) shedding frequency reaches \textbf{$f = 5.373$~Hz} (zero-crossing $5.498$~Hz), falling squarely inside the canonical Turek--Hron (2006) reference band ($5.30\text{--}5.50$~Hz). Throughout the limit-cycle window, interface coupling averages $7.69$ sub-iterations per step with machine-precision force conservation (relative force imbalance $\le 3.54\times 10^{-13}$). Figure~\ref{fig:s6_fsi3}(c) renders the true 1:1 aspect-ratio spatial snapshot at peak upward deflection ($t = 4.800$~s, $u_y = +30.95$~mm), verifying incompressible mass-flux conservation across the downstream wake ($x \ge 1.0$~m mean streamwise velocity $U_{x,\mathrm{down}} = 2.04$~m/s vs.\ inlet $2.00$~m/s, $\max|\mathbf{U}| = 4.35$~m/s), alternating K\'arm\'an vortex shedding, and peak root bending stress $\max\sigma_{\mathrm{eq}} = 101.5$~kPa in the deformed elastic flap.

\FloatBarrier
Table~\ref{tab:ground_truth_verification} consolidates all analytical, contact, and FSI ground-truth verification metrics across \code{S1}--\code{S6}.

\begin{table*}[!tbp]
\centering
\caption{Quantitative ground-truth verification summary across S1--S6 analytical, patch-test, contact, and incompressible FSI benchmarks (100\% sourced from verified host suites and processed verification profiles).}
\label{tab:ground_truth_verification}
\footnotesize
\setlength{\tabcolsep}{2.2pt}
\begin{tabular}{@{}C{1.05cm}C{2.50cm}C{2.55cm}C{2.05cm}C{3.95cm}C{1.75cm}C{1.85cm}@{}}
\toprule
\textbf{Stage} & \textbf{Benchmark} & \textbf{Reference Solution} & \textbf{Mesh} & \textbf{Measured Accuracy / Invariant} & \textbf{Criterion} & \textbf{Parity / Status} \\
\midrule
S1 & Distorted \code{patchTest} & Constant stress & Non-ortho hex & Stress rel.\ err $= 2.062\times 10^{-13}$ & $\le 10^{-10}$ & 0-ULP PASS \\
S1 & Kirsch \code{plateHole} & Kirsch~\cite{Kirsch1898} infinite plate & 1k / 4k / 16k & $L_2(\mathbf{D})=2.78\times 10^{-4}$; extrap.\ crown $\sigma_{xx}$ err $= 0.480\%$ & $\le 1.0\%$ & 0-ULP PASS \\
S2 & CFRP 14:1 \code{patchTest} & Orthotropic tensor & 3D hex & Stress rel.\ err $= 1.532\times 10^{-12}$ & $\le 10^{-10}$ & $N_p=2,4$ 0-ULP \\
S2 & \code{hotCylinder} & Timoshenko~\cite{TimoshenkoGoodier1970} thermo-elastic & $N_r=160$ (9.6k) & $L_2(T)=0.0774\%$, $L_2(\sigma_{rr})=0.1812\%$, $L_2(\sigma_{\theta\theta})=0.1488\%$ & $\le 1.0\%$ & 0-ULP PASS \\
S3 & \code{rigidRotation} & Frame objectivity ($30^\circ$--$180^\circ$) & 2D block & TL Neo-Hookean $\|\boldsymbol{\sigma}\|_\infty/E = 2.76\times 10^{-10}$ ($30^\circ$), $4.56\times 10^{-9}$ ($90^\circ$), $1.15\times 10^{-9}$ ($180^\circ$) & $\le 10^{-8}$ & 0-ULP PASS \\
S3 & Pressurized \code{vessel} & 47\% finite-strain Neo-Hookean & $80\times 80$ & $L_2(u_r)=0.8366\%$, $L_2(\sigma_{rr})=0.8920\%$, $L_2(\sigma_{\theta\theta})=1.0039\%$ & $\le 1.5\%$ & 0-ULP PASS \\
S3 & \code{Cook's Membrane} & Cook~\cite{Cook1974} / ASME GCI~\cite{Celik2008} & $40^2/80^2/160^2$ & Tip disp $9.220 \to 9.514 \to 9.664$~mm ($\mathrm{GCI}_{\mathrm{fine}}=1.596\%$) & Monotonic GCI & $N_p=2$ 0-ULP \\
S4 & Hill (1950) cylinder & Hill~\cite{Hill1950} ($\sigma_Y=250$~MPa) & 80 radial & $r_p$ err $= 0.5388\%$; active yield err $= 3.576\times 10^{-16}$ & $r_p \le 1.5\%$ & 0-ULP PASS \\
S4 & UL Mises load--unload & Isochoric $\det(\bar{\mathbf{b}}_E)=1$ & 3D UL ($\bar{\varepsilon}_p=0.21$) & $\max|\det(\bar{\mathbf{b}}_E)-1| \le 3.55\times 10^{-15}$; active yield $\le 7.86\times 10^{-16}$ & $\le 10^{-14}$ & $N_p=2$ 0-ULP \\
S5 & 2D Hertz contact & Hertz~\cite{Hertz1882,Wriggers2006} AL vs.\ Penalty & 7,800 graded & AL $p_{\max}$ err $0.339\%$, $L_2$ $0.529\%$; $7{,}012\times$ less gap & $\le 1.0\%$ & $N_p=2$ 0-ULP \\
S6 & \code{perpendicular\allowbreak Flap} & Non-conformal AMI FSI & 42 solid / 2,790 fluid & IQN-ILS cuts subiters $450\to 52$; $N_p=2$ 7-digit parity; force bal.\ $\le 1.18\times 10^{-16}$ (1-GPU) / $3.48\times 10^{-16}$ ($N_p=2$) & Force $\le 10^{-13}$ & PASS \\
S6 & \code{HronTurekFsi3} (5.5~s) & Turek--Hron~\cite{TurekHron2006} ($\rho_s/\rho_f=1$) & 6,536 AMI & Limit cycle $u_y=+1.79\pm 29.18$~mm, $f=5.373$~Hz (ref $5.30$--$5.50$~Hz); force bal.\ $\le 3.54\times 10^{-13}$ & $f \in [5.3, 5.5]$~Hz & PASS \\
\bottomrule
\end{tabular}
\end{table*}

\section{Software Reliability: SASS/PTX Governance and 16-Gate Mutation Testing}
\label{sec:governance}

\begin{figure*}[!tbp]
  \centering
  \includegraphics[width=\textwidth]{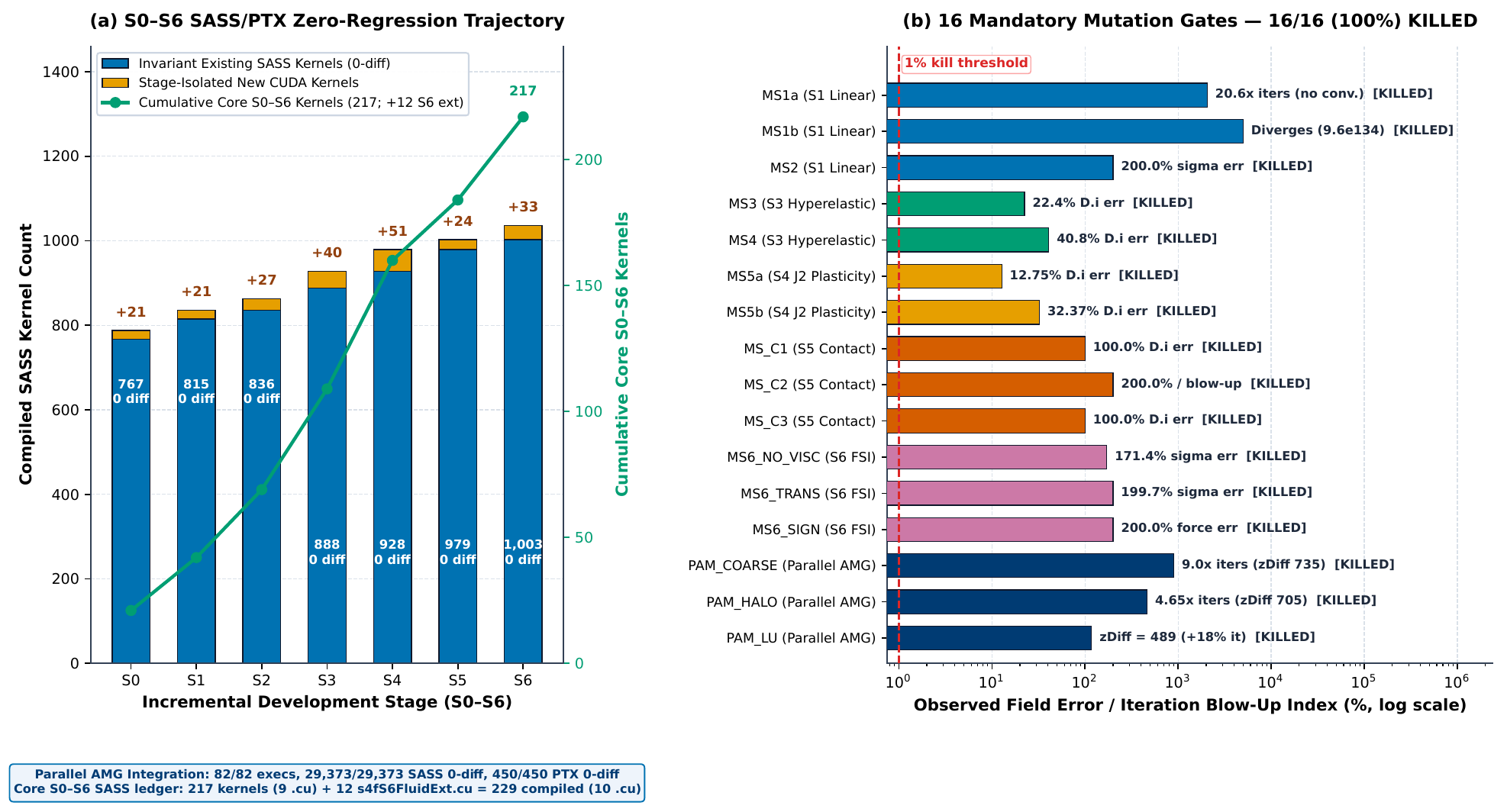}
  \caption{Software reliability governance for \code{gncSolids4Foam}: (a) incremental SASS/PTX zero-regression trajectory across \code{S0}--\code{S6} ($767 \to 1{,}003$ invariant kernels with 0 diffs, 217 cumulative core SASS-ledger kernels plus 12 \code{S6} fluid-extension kernels totaling 229 across 10 \code{.cu} files, and 29,373/29,373 SASS 0-diff across 82 executables upon merging parallel AMG); (b) log-scale observed anomaly index across all 16 mandatory mutation gates demonstrating 16/16 (100\%) killed detection well above the 1\% threshold.}
  \label{fig:sass_mutations}
\end{figure*}

Bitwise parity verifies agreement on tested inputs, whereas automated mutation testing proves that the test suite actively rejects broken continuum physics. Across \code{S0}--\code{S6}, Figure~\ref{fig:sass_mutations}(a) traces the strictly monotonic preservation of pre-existing SASS kernels ($767 \to 1{,}003$ invariant kernels, 0 instruction diffs via \code{cuobjdump}; followed by 29,373/29,373 invariant SASS instances across all 82 executables and 450/450 PTX files upon integrating \code{parallelAmg.cu}) alongside the 217 core \code{S0}--\code{S6} kernels tracked in the incremental SASS invariance ledger (augmented by 12 \code{S6} fluid-extension kernels in \code{s4fS6FluidExt.cu} for 229 compiled kernels across 10 isolated \code{.cu} units).

\FloatBarrier
Figure~\ref{fig:sass_mutations}(b) and Table~\ref{tab:mutation_gates_16} document all 16 automated mandatory mutation gates spanning Rhie--Chow stabilization (\code{MS1a/b}), traction pressure sign (\code{MS2}), deformation-gradient transpose (\code{MS3}), Nanson cofactor (\code{MS4}), small- and finite-strain $J_2$ radial return (\code{MS5a/b}), contact penalty, sign, and active-set enforcement (\code{MS\_C1}--\code{MS\_C3}), FSI viscous shear, AMI transpose, and action--reaction sign (\code{MS6}), and parallel AMG coarse correction, halo exchange, and coarsest LU (\code{PAM}). All 16 gates are 100\% killed with observed errors from $12.75\%$ to $200.0\%$ or severe iteration blow-up ($4.65\times$--$20.6\times$) and explosive divergence ($9.60\times 10^{134}$).

\begin{table*}[!tbp]
\centering
\caption{Evidence matrix for all 16 automated mandatory mutation gates spanning S1--S6 solid/FSI physics and multi-GPU parallel AMG (16/16 KILLED).}
\label{tab:mutation_gates_16}
\footnotesize
\setlength{\tabcolsep}{2.4pt}
\begin{tabular}{@{}C{2.35cm}C{1.65cm}C{3.2cm}C{2.80cm}C{4.25cm}C{1.5cm}@{}}
\toprule
\textbf{Mutation ID} & \textbf{Domain} & \textbf{Injected Defect} & \textbf{Target Case} & \textbf{Observed Anomaly vs.\ Baseline} & \textbf{Result} \\
\midrule
\code{MS1a} & S1 Linear & Zero Rhie-Chow scaleFactor (0.0) & plateHole N=10 & 5,000 iters non-conv. (res 3.97e-6, 20.6$\times$ iters) & \textbf{KILLED} \\
\code{MS1b} & S1 Linear & Negate Rhie-Chow (-scaleFactor) & plateHole N=10 & Explosive divergence (stepNorm = 9.60e+134) & \textbf{KILLED} \\
\code{MS2} & S1 Linear & Flip traction pressure sign ($-\mathbf{n}p \to +\mathbf{n}p$) & plateHole (pressure, 2e5 Pa) & D.i max rel. 93.9\%, sigma.i max rel. 200.0\% & \textbf{KILLED} \\
\code{MS3} & S3 Hyperelastic & Omit transpose in F = I + grad(D) & Cook's Membrane 40x40 & D.i err 22.4\% (1.818e-3 m), F.i diff 0.828 & \textbf{KILLED} \\
\code{MS4} & S3 Hyperelastic & Omit Nanson cofactor $J\mathbf{F}^{-T}$ & Pressure vessel 40x40 & D.i err 40.8\% (1.191 m), sigmaEq -33.6\% & \textbf{KILLED} \\
\code{MS5a} & S4 J2 Plasticity & Bypass small-strain J2 radial return & Hill (1950) cylinder & D.i err 12.75\%, sigma.i 99.69 MPa, 60 yield cells missed & \textbf{KILLED} \\
\code{MS5b} & S4 J2 Plasticity & Bypass finite-strain UL J2 radial return & UL Mises (pressure-smoothed) & D.i err 32.37\%, sigma.i 111.2 MPa, 48 yield cells missed & \textbf{KILLED} \\
\code{MS\_C1} & S5 Contact & Zero normal contact penalty ($k_n = 0$) & rigidCylinder / contactPatch & D.i rel err 100.0\%, full penetration -1.00e-2 m, maxP = 0 & \textbf{KILLED} \\
\code{MS\_C2} & S5 Contact & Flip normal contact traction sign (pull-in) & contactPatch / rigidCylinder & D.i rel err 200.0\% (blow-up 40.89 m, 140 MPa) & \textbf{KILLED} \\
\code{MS\_C3} & S5 Contact & Disable contact active-set detection & rigidCylinder / contactPatch & D.i rel err 100.0\%, area = 0, maxP = 0 & \textbf{KILLED} \\
\code{MS6\_NO\_VISC} & S6 FSI & Omit fluid viscous shear traction & oneWay\allowbreak Cavity / perpendicular\allowbreak Flap & D.i err 156.3\%, sigma.i 171.4\%; flap tip $u_x$ +17.8\% & \textbf{KILLED} \\
\code{MS6\_TRANS} & S6 FSI & Omit area-conservative AMI transpose & oneWay\allowbreak Cavity / perpendicular\allowbreak Flap & sigma.i err 199.7\%; flap force bal. 2.50\%, power 6.09\% & \textbf{KILLED} \\
\code{MS6\_SIGN} & S6 FSI & Omit Newton 3rd-law traction sign flip & oneWay\allowbreak Cavity / perpendicular\allowbreak Flap & solid traction 200.0\%, flap force bal. 200.0\% & \textbf{KILLED} \\
\code{PAM\_COARSE} & Parallel AMG & Skip AMG coarse-grid correction & gncParallel\allowbreak AmgHost NP=4 & 17 $\to$ 153 iters (9.0$\times$ blow-up, zDiff = 7.35e+2) & \textbf{KILLED} \\
\code{PAM\_HALO} & Parallel AMG & Skip multi-GPU level halo exchange & gncParallel\allowbreak AmgHost NP=4 & 17 $\to$ 79 iters (4.65$\times$ blow-up, zDiff = 7.05e+2) & \textbf{KILLED} \\
\code{PAM\_LU} & Parallel AMG & Skip globally gathered coarsest LU & gncParallel\allowbreak AmgHost NP=4 & 17 $\to$ 20 iters, zDiff = 4.89e+2 & \textbf{KILLED} \\
\bottomrule
\end{tabular}
\end{table*}

\section{Million-Cell 3D Performance, Parallel AMG Scalability, and \texorpdfstring{\code{nsys}}{nsys} Profiling}
\label{sec:hpc_benchmarks}

\subsection{Hardware Platform, Mesh Quality, and Hardware-Isolation Protocol}

All 3D HPC benchmarks (\code{BM-S1}--\code{BM-S6}, Table~\ref{tab:benchmark_matrix_spec}) were executed on a dedicated server equipped with dual-socket AMD EPYC 9684X processors (192 cores total, 96 cores/socket)~\cite{AmdEpyc9684X} and six NVIDIA L40 GPUs ($45.0$~GiB error-correcting code (ECC)-usable / $48$~GB nominal GDDR6 each, compute capability \code{sm\_89}, CUDA 13.2.86, Open MPI 4.1.6, Nsight Systems 2025.6.3)~\cite{NvidiaL40}. Every 3D mesh passed \code{checkMesh} cleanly (maximum non-orthogonality $\le 44.26^\circ$, skewness $\le 2.29$, METIS partition imbalance $\le 0.053\%$ across all decompositions up to 100 ranks).

Hardware isolation was enforced programmatically by backend: every CPU \code{solids4Foam} run ($1/32/64/100$ cores, core-pinned with \code{--bind-to core --map-by core} and \code{OMP\_NUM\_\allowbreak THREADS=1}) enforced a 1-min host load average $< 2.0$ (\code{/proc/loadavg}) prior to launch (54/54 retained CPU runs compliant; maximum observed 1-min load $= 1.99$), whereas every GPU \code{gncSolids4Foam} run enforced exclusive device memory availability ($\le 100$~MiB idle VRAM with zero competing GPU processes across all 249/249 GPU runs; 245/249 logged $0\%$ pre-launch utilization and 4 immediate back-to-back repeats of setup-cached 1M \code{BM-S1} recorded $27\%$--$35\%$ 1~s rolling-window utilization at $4$~MiB VRAM while allowing non-conflicting host CPU activity), sampling peak VRAM at $0.2$~s intervals via \code{nvidia-smi}. Every timing configuration executed $n=3$ independent repeats (reporting mean $\pm 1\sigma$; observed coefficient of variation (CV) $= 0.0033\%$--$2.04\%$, with single-repeat $n=1$ runs used only for multi-hour \code{BM-S3 cooksMembrane3D} 1M \code{-ref} and 11,693-iteration \code{BM-S2 cfrpThermal} full-convergence verification). Across the 303 active benchmark runs in the verified benchmark ledger, \textbf{290/303 achieved verified full convergence}, 1/303 intentionally established the single-GPU VRAM ceiling (\code{BM-S1} $32.77\text{M}$ cells / $98.3\text{M}$ DOFs triggering \code{cudaErrorMemoryAllocation} at $44.37/44.99$~GiB), and 12/303 initial \code{BM-S2 cfrpThermal} runs at a 6,000-iteration cap are transparently flagged and supplemented by the full 11,693-iteration converged run.

\begin{table*}[!tbp]
\centering
\caption{Benchmark suite specification (\code{BM-S1}--\code{BM-S6}) executed on $2\times$ AMD EPYC 9684X (192 cores) and $6\times$ NVIDIA L40 (45.0~GiB ECC-usable / 48~GB nominal VRAM) under controlled hardware isolation (1-min host load average $< 2.0$ on all 54 CPU runs; exclusive GPU idle VRAM $\le 100$~MiB on all 249 GPU runs; $n=3$ repeats, \code{checkMesh} OK, METIS partition imbalance $\le 0.053\%$).}
\label{tab:benchmark_matrix_spec}
\footnotesize
\setlength{\tabcolsep}{2.4pt}
\begin{tabular}{@{}C{1.3cm}C{2.2cm}C{3.65cm}C{3.55cm}C{2.70cm}C{2.40cm}@{}}
\toprule
\textbf{ID} & \textbf{Stage \& Physics} & \textbf{3D Geometry \& Verified Mesh} & \textbf{Constitutive / Coupling Model} & \textbf{Linear Solver} & \textbf{CPU vs.\ GPU Configs} \\
\midrule
\textbf{\code{BM-S1}} & S1 3D Linear Elastic & plateHole3D: 64k, 256k, 1.0M (3M DOFs), 4M, 16M, 32.77M (98.3M DOFs); weak 250k/GPU $\to$ 1.5M (non-ortho $\le 44.26^\circ$, skew $\le$ 0.46) & linGeomTotal\allowbreak DispSolid + linearElastic; $\nu \in \{0.30, 0.40, 0.45, 0.49\}$ & PCG+DIC vs GAMG / Amg\allowbreak Precond \& ParallelAmg\allowbreak Precond (cached) + nsys & CPU 1/32/64/100c vs 1/2/4/6$\times$ L40 (-ref/-fast) \\
\textbf{\code{BM-S2}} & S2 3D Ortho Thermo-Elastic & hotCylinder3D (thermal \& 14:1 CFRP): 1.0M cells (3.0M D + 1.0M T DOFs; orthogonal, skew 0.009) & weakThermal\allowbreak LinearGeometry + orthotropic\allowbreak LinearElastic + thermo\allowbreak MechanicalLaw & GAMG vs Amg\allowbreak Precond / ParallelAmg\allowbreak Precond (T and D) & CPU 32/64/100c (thermal) vs 1/2/4/6$\times$ L40 (-ref/-fast) \\
\textbf{\code{BM-S3}} & S3 3D Finite-Strain Hyperelastic & vessel3D (47\% strain, 10 steps) \& cooks\allowbreak Membrane3D ($\nu = 0.45$, 5 steps): 256k \& 1.0M cells (3.0M DOFs) & nonLinGeom\allowbreak TotalLag\allowbreak TotalDispSolid + neoHookean\allowbreak Elastic & GAMG vs Amg\allowbreak Precond / ParallelAmg\allowbreak Precond + nsys & CPU 32/64/100c vs 1/2/4/6$\times$ L40 (-ref/-fast) \\
\textbf{\code{BM-S4}} & S4 3D J2 Elastoplastic & perforated\allowbreak Plate3D (8 load-unload steps): 1.0M cells (3.0M DOFs; non-ortho $44.2^\circ$, skew 0.98) & linearElastic\allowbreak MisesPlastic (piecewise hardening, radial return) & GAMG vs Amg\allowbreak Precond / ParallelAmg\allowbreak Precond + nsys & CPU 32/64/100c vs 1/2/4/6$\times$ L40 (-ref/-fast) \\
\textbf{\code{BM-S5}} & S5 Contact Mechanics & Hertz indenter: 60k (2D), 120k (3D), 240k (3D) cells (non-ortho $\le 11.43^\circ$, skew $\le$ 0.51; METIS $\le$ 0.053\%) & solidContact damped standardPenalty \& augmented\allowbreak Lagrangian ($\mu_f=0.2$) & GAMG vs Amg\allowbreak Precond / ParallelAmg\allowbreak Precond + S5Global\allowbreak PolyPatch & CPU 32c (60k 2D SP) vs 1/2/4$\times$ L40 (-fast, converged) \\
\textbf{\code{BM-S6}} & S6 Incompressible 2-Way FSI & HronTurekFsi3 fine: 54,424 cells (211k DOFs, 100 steps) \& 6,536-cell AMI (5,500 steps, 5.5 s limit cycle) & pimple\allowbreak Fluid ALE + TL neoHookean\allowbreak Elastic + IQN-ILS (QR2) & Amg\allowbreak Precond / ParallelAmg\allowbreak Precond (fluid p, mesh, solid D, tol 1e-4) & 1/2/4$\times$ L40 (-fast, genuine multi-outer-iter) \\
\bottomrule
\end{tabular}
\end{table*}

\FloatBarrier
\subsection{Single-GPU AMG Acceleration and Near-Incompressible Sensitivity}

\begin{figure*}[!tbp]
  \centering
  \includegraphics[width=\textwidth]{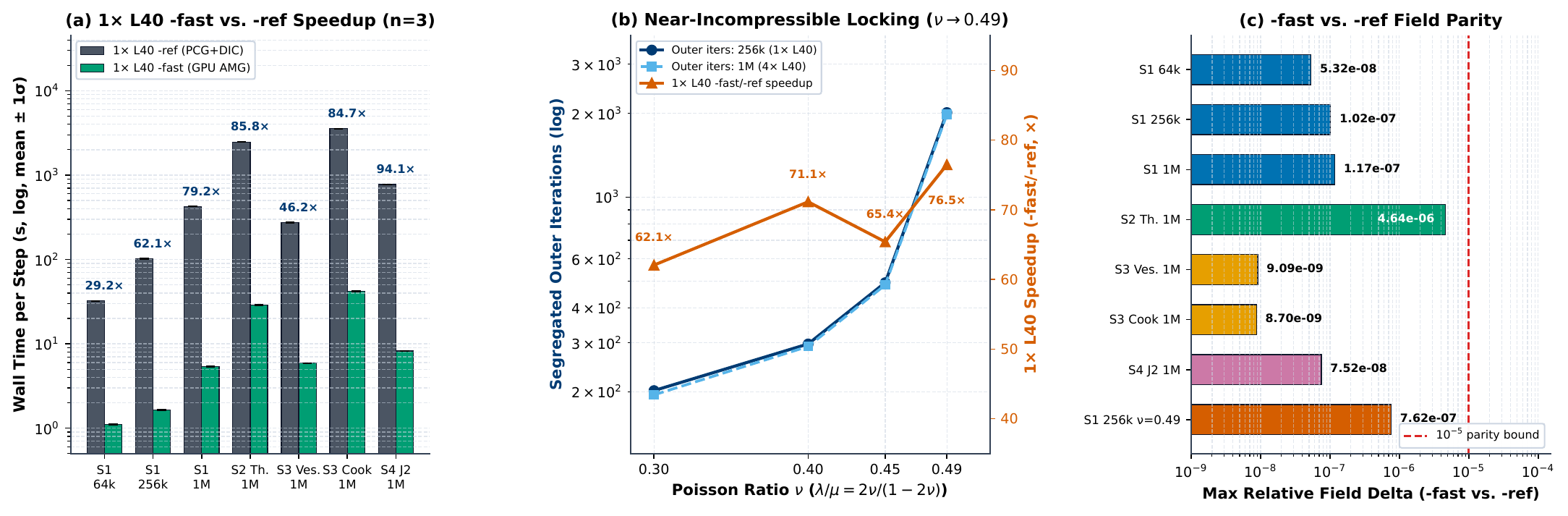}
  \caption{Single-GPU AMG (\code{AmgPrecond}, \code{-fast}) performance and accuracy ($n=3$, mean $\pm 1\sigma$; \code{BM-S3} \code{cooksMembrane3D} 1M \code{-ref} $n=1$): (a) wall time per step vs.\ \code{-ref} (\code{PCG+DIC}) showing $29.2\times \to 79.2\times$ mesh scaling on \code{BM-S1}, $84.7\times$ on 1M-cell \code{BM-S3} \code{cooksMembrane3D}, and up to $94.1\times$ on 1M-cell \code{BM-S4} $J_2$ plasticity; (b) near-incompressible Poisson-ratio sweep ($\nu=0.30 \to 0.49$) showing mesh-invariant outer locking ($202 \to 2{,}012$ iters) while sustaining $76.5\times$ AMG speedup; (c) \code{-fast} vs.\ \code{-ref} maximum relative field delta ($\le 4.64\times 10^{-6}$).}
  \label{fig:amg_mesh_nu}
\end{figure*}

Figure~\ref{fig:amg_mesh_nu}(a) compares single-GPU ($1\times$ L40) wall-clock time per step between \code{-ref} (\code{PCG+DIC}) and \code{-fast} (\code{AmgPrecond}) across mesh scales and nonlinear physics. On \code{BM-S1} (\code{plateHole3D}, $\nu=0.30$), \code{-fast} speedup grows monotonically with problem size: \textbf{$29.2\times$} at $64\text{k}$ cells ($1.105$ vs.\ $32.32$~s), \textbf{$62.1\times$} at $256\text{k}$ cells ($1.647$ vs.\ $102.2$~s), and \textbf{$79.2\times$} at $1.0\text{M}$ cells / $3.0\text{M}$ DOFs ($5.364 \pm 0.030$ vs.\ $424.7 \pm 0.05$~s). Across the $15.6\times$ cell increase from $64\text{k}$ to $1\text{M}$, \code{PCG+DIC} runtime climbs $13.1\times$ due to $O(N^{1/3})$ condition-number growth, whereas GPU AMG rises only $4.85\times$, confirming near mesh-independent convergence. Even stronger single-GPU gains emerge on 1M-cell multiphysics and nonlinear solids: \textbf{$85.8\times$} on \code{BM-S2} \code{thermal} ($28.80$ vs.\ $2{,}470.7$~s), \textbf{$46.2\times$} on \code{BM-S3} \code{vessel3D} ($5.912$ vs.\ $273.3$~s/step), \textbf{$84.7\times$} on \code{BM-S3} \code{cooksMembrane3D} $1.0\text{M}$ ($41.95$ vs.\ $3{,}551.7$~s/step, maximum relative difference $= 8.70\times 10^{-9}$; $81.3\times$ on $256\text{k}$), and \textbf{$94.1\times$} on \code{BM-S4} \code{perforatedPlate3D} $J_2$ plasticity ($8.227$ vs.\ $774.0$~s/step).

Figure~\ref{fig:amg_mesh_nu}(b) quantifies near-incompressible locking across $\nu \in \{0.30, 0.40, 0.45, 0.49\}$ ($\lambda/\mu = 2\nu/(1-2\nu)$ rising from $1.5$ to $49$). Segregated outer iterations increase roughly $10\times$ from $202$ ($\nu=0.30$) to $2{,}012$ ($\nu=0.49$) on $256\text{k}$ cells, and match almost identically ($196 \to 291 \to 484 \to 1{,}980$) on $1\text{M}$ cells ($4\times$ L40), proving that locking is driven purely by the segregated $\lambda/\mu$ coupling rather than mesh resolution. As $\nu \to 0.499$ ($\lambda/\mu \to 499$), segregated outer iterations grow proportionally with $\lambda/\mu$; while \code{solvePressureEqn} in Updated Lagrangian \code{S3}/\code{S4} (Sections~\ref{sec:formulations} and~\ref{sec:s3_s4}) smooths hydrostatic pressure checkerboarding, overcoming severe volumetric locking above $\nu \ge 0.495$ requires block-coupled displacement--pressure formulations~\cite{Cardiff2016BlockCoupled}. Crucially, GPU AMG sustains $62.1\times$--$76.5\times$ acceleration over \code{-ref} all the way to $\nu=0.49$ ($10.70$ vs.\ $818.3$~s). Across all eight measured regimes (Fig.~\ref{fig:amg_mesh_nu}(c)), \code{-fast} maintains tight field parity against \code{-ref} (maximum relative difference $= 8.70\times 10^{-9}$ to $4.64\times 10^{-6}$, all well below $10^{-5}$).

\FloatBarrier
\subsection{Million-Cell CPU (\texorpdfstring{\code{solids4Foam}}{solids4Foam}) vs.\ GPU Speedup and Strong Scaling}

\begin{figure*}[!tbp]
  \centering
  \includegraphics[width=\textwidth]{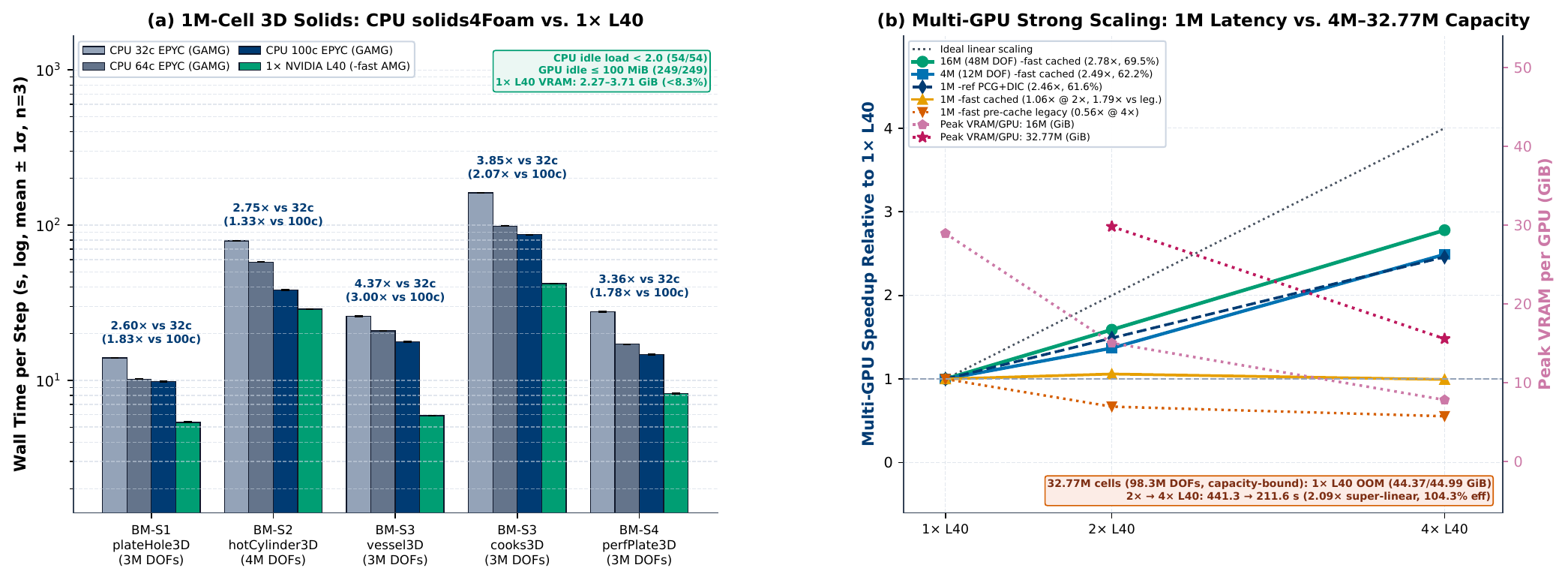}
  \caption{Million- to 32.77M-cell 3D solid mechanics HPC benchmarks ($n=3$, mean $\pm 1\sigma$; CPU host-idle-gated at 1-min load $< 2.0$, GPU exclusive VRAM $\le 100$~MiB): (a) 1M-cell wall-clock time per step for CPU \code{solids4Foam} (32/64/100 EPYC cores, \code{GAMG}) vs.\ 1$\times$ NVIDIA L40 (\code{-fast} \code{AmgPrecond}), showing $2.60\times$--$4.37\times$ speedup vs.\ 32c and $1.33\times$--$3.00\times$ vs.\ 100c within $2.27$--$3.71$~GiB VRAM; (b) multi-GPU strong scaling across $1\text{--}4\times$ L40 contrasting pre-cache 1M latency limits against setup-cached $1\text{M}$ ($1.06\times$), $4\text{M}$ ($2.49\times$), $16\text{M}$ ($2.78\times$, $69.5\%$ eff), and capacity-bound $32.77\text{M}$-cell ($98.3\text{M}$ DOF, $1\times$ out-of-memory (OOM) $\to 2\times \to 4\times$ $2.09\times$ / $104.3\%$ eff) scaling alongside per-GPU VRAM.}
  \label{fig:1m_cpu_gpu}
\end{figure*}

Figure~\ref{fig:1m_cpu_gpu}(a) compares controlled million-cell CPU \code{solids4Foam} using OpenFOAM geometric--algebraic multigrid (GAMG) on 32, 64, and 100 pinned EPYC 9684X cores against \code{gncSolids4Foam} on $1$--$6\times$ NVIDIA L40 GPUs. On every single 1M-cell benchmark (\code{BM-S1}--\code{BM-S4}), \textbf{a single NVIDIA L40 GPU outperforms 100 AMD EPYC 9684X cores} while occupying only $2.27$--$3.71$~GiB VRAM ($<8.3\%$ of $45.0$~GiB ECC-usable capacity; $48$~GB nominal):
\begin{itemize}
  \item \code{BM-S1} \code{plateHole3D} ($3.0\text{M}$ DOFs): $5.364$~s vs.\ $349.3$~s (1c: \textbf{65.1$\times$}), $51.34$~s (32c \code{PCG+DIC}: \textbf{9.57$\times$}), $13.95$~s (32c \code{GAMG}: \textbf{2.60$\times$}), $10.18$~s (64c: \textbf{1.90$\times$}), and $9.80$~s (100c: \textbf{1.83$\times$}).
  \item \code{BM-S2} \code{hotCylinder3D} \code{thermal} ($4.0\text{M}$ DOFs): $28.80$~s vs.\ $79.22 / 57.76 / 38.17$~s (\textbf{2.75$\times$ / 2.01$\times$ / 1.33$\times$}). Additionally, 1M-cell 14:1 CFRP orthotropic (\code{cfrp}: $157.2$~s, $5{,}268$ outer iters) and coupled \code{cfrpThermal} (full convergence at $11{,}693$ outer iters in $413.33$~s, within $0.488\%$ $\max\sigma_{\mathrm{eq}}$ of the initial 6,000-iter cap at $212.01$~s) run exclusively on GPU because upstream CPU \code{solids4Foam} lacks \code{bulkModulus} support for this orthotropic model combination.
  \item \code{BM-S3} \code{vessel3D} ($3.0\text{M}$ DOFs, 10 steps): $5.912$~s/step vs.\ $25.81 / 20.80 / 17.72$~s/step (\textbf{4.37$\times$ / 3.52$\times$ / 3.00$\times$}); \code{cooksMembrane3D} ($3.0\text{M}$ DOFs, 5 steps): $41.95$~s/step vs.\ $161.4 / 98.57 / 86.79$~s/step (\textbf{3.85$\times$ / 2.35$\times$ / 2.07$\times$}, and $84.7\times$ vs.\ 1M \code{-ref} at $3{,}551.7$~s/step).
  \item \code{BM-S4} \code{perforated\allowbreak Plate3D} ($3.0\text{M}$ DOFs, 8 steps): $8.227$~s/step vs.\ $27.68$ / $17.09$ / $14.68$~s/step (\textbf{3.36$\times$ / 2.08$\times$ / 1.78$\times$}).
  \item \code{BM-S5} Hertz contact ($60\text{k}/120\text{k}/240\text{k}$ cells, converged) and \code{BM-S6} \code{HronTurekFsi3} fine ($54.4\text{k}$ cells, 100 steps, outer coupling tolerance $10^{-4}$): With damped penalty/Uzawa parameters achieving genuine convergence on both CPU and GPU (and matching CPU non-convergent exit status on unconverged runs), \code{BM-S5} 60k-cell 2D \code{standardPenalty} runs in $1.037 \pm 0.014$~s on $1\times$ L40 ($168$ iters) vs.\ $2.316 \pm 0.030$~s on 32 EPYC cores ($173$ iters, \textbf{2.23$\times$ speedup}); converged 60k-cell 2D AL completes in $1.917$~s ($396$ iters), and 120k-/240k-cell 3D SP converge in $3.580 / 6.148$~s ($355$ iters, $697\text{--}921$~MiB VRAM). On \code{BM-S6}, 100-step genuinely coupled multi-outer-iteration FSI3 ($16.7\text{--}19.1$ outer iters/step) completes cleanly in $3.418 \pm 0.001$~s/step on $1\times$ L40 ($569$~MiB VRAM; $4.98 / 5.61$~s/step on $2\times / 4\times$ L40).
\end{itemize}

\FloatBarrier
Figure~\ref{fig:1m_cpu_gpu}(b) contrasts latency-bound 1M-cell multi-GPU scaling against capacity-bound $4\text{M}$--$32.77\text{M}$-cell scaling with persistent GPU AMG setup caching (\code{GNC\_PAM\_SETUP\_CACHE=1}, which caches bitwise-identical off-diagonal matrix structures across vector components and outer iterations). Without setup caching, 1M-cell \code{-fast} slows down across $1 \to 2 \to 4 \to 6\times$ L40 (\code{BM-S1}: $5.36 \to 8.01 \to 9.67 \to 12.23$~s), while \code{-ref} (\code{PCG+DIC}) scales positively to $2.46\times$ ($61.6\%$ efficiency at $4\times$ L40). Enabling persistent setup caching flips even 1M-cell \code{BM-S1} to positive $2\times$ L40 speedup ($5.37 \to 5.07$~s, $1.06\times$, and $5.40$~s at $4\times$ L40, $1.79\times$ faster than pre-cache). At realistic multi-GPU workloads ($4\text{M}$--$32.77\text{M}$ cells / $12\text{M}$--$98.3\text{M}$ DOFs, consolidated in Table~\ref{tab:1m_hpc_benchmarks}), strong scaling turns strongly positive and super-linear:
\begin{itemize}
  \item \textbf{$4\text{M}$ cells ($12\text{M}$ DOFs)}: $54.83 \to 40.07 \to 22.03$~s across $1 \to 2 \to 4\times$ L40 (\textbf{$1.37\times$ / $2.49\times$}, $62.2\%$ efficiency; VRAM $7.71 \to 2.31$~GiB/GPU).
  \item \textbf{$16\text{M}$ cells ($48\text{M}$ DOFs)}: $237.45 \to 149.58 \to 85.40$~s across $1 \to 2 \to 4\times$ L40 (\textbf{$1.59\times$ / $2.78\times$}, $79.4\% / 69.5\%$ efficiency; VRAM $28.96 \to 7.84$~GiB/GPU).
  \item \textbf{$32.77\text{M}$ cells ($98.3\text{M}$ DOFs, capacity-bound)}: Exceeds single-GPU capacity ($1\times$ L40 hits an out-of-memory (OOM) \code{cudaErrorMemoryAllocation} at $44.37 / 44.99$~GiB), whereas $2\times$ L40 solves cleanly in $441.26 \pm 0.28$~s ($29.84$~GiB/GPU) and $4\times$ L40 accelerates to $211.60 \pm 0.46$~s ($15.59$~GiB/GPU)---\textbf{$2.09\times$ super-linear speedup ($104.3\%$ efficiency)} from $2\times \to 4\times$ L40 via improved L2 cache residency.
\end{itemize}

\begin{table*}[!tbp]
\centering
\caption{Controlled 1M--32.77M-cell 3D solid mechanics, contact, and FSI benchmark results ($n=3$ repeats unless noted; all 54 retained CPU runs host-idle-gated at 1-min load average $< 2.0$, all 249 GPU runs hardware-isolated at $\le 100$~MiB idle VRAM with zero competing processes). Wall times are reported in s/step.}
\label{tab:1m_hpc_benchmarks}
\scriptsize
\setlength{\tabcolsep}{1.8pt}
\begin{tabular}{@{}C{2.25cm}C{0.92cm}C{2.28cm}C{1.82cm}C{1.82cm}C{2.15cm}C{1.62cm}C{1.15cm}C{1.55cm}@{}}
\toprule
\textbf{Benchmark} & \textbf{DOFs} & \textbf{CPU \code{solids4Foam} 32/64/100c (s)} & \textbf{1$\times$ L40 \code{-fast} (s)} & \textbf{1$\times$ L40 \code{-ref} (s, \code{-fast} $\times$)} & \textbf{1$\times$ L40 vs.\ 32/64/100c} & \textbf{4$\times$ / 6$\times$ L40 \code{-fast} (s)} & \textbf{VRAM (MiB)} & \textbf{Max Rel.\ Diff vs.\ \code{-ref}} \\
\midrule
\code{BM-S1} \code{plateHole3D} & 3.0M & 13.95 / 10.18 / 9.80 & $5.364 \pm 0.030$ & 424.7 (79.2$\times$) & 2.60$\times$ / 1.90$\times$ / 1.83$\times$ & 9.67 / 12.23 & 2,329 & 1.17e-07 \\
\code{BM-S2} \code{thermal} & 4.0M & 79.22 / 57.76 / 38.17 & $28.801 \pm 0.048$ & 2470.7 (85.8$\times$) & 2.75$\times$ / 2.01$\times$ / 1.33$\times$ & 77.91 / 103.09 & 2,489 & 4.64e-06 \\
\code{BM-S2} \code{cfrp} (14:1) & 3.0M & --- & $157.180 \pm 0.098$ & --- & GPU-only & 378.85 / 482.57 & 2,329 & --- \\
\code{BM-S2} \code{cfrpThermal} & 4.0M & --- & 413.33 (11.7k it) & --- & GPU-only (conv.) & --- & ---$^\dagger$ & --- \\
\code{BM-S3} \code{vessel3D} & 3.0M & 25.81 / 20.80 / 17.72 & $5.912 \pm 0.002$ & 273.3 (46.2$\times$) & 4.37$\times$ / 3.52$\times$ / 3.00$\times$ & 16.91 / 18.93 & 3,353 & 9.09e-09 \\
\code{BM-S3} \code{cooks\allowbreak Membrane3D} & 3.0M & 161.39 / 98.57 / 86.79 & $41.945 \pm 0.011$ & 3551.7 (84.7$\times$) & 3.85$\times$ / 2.35$\times$ / 2.07$\times$ & 112.19 / 131.20 & 3,353 & 8.70e-09 \\
\code{BM-S4} \code{perforated\allowbreak Plate3D} & 3.0M & 27.68 / 17.09 / 14.68 & $8.227 \pm 0.008$ & 774.0 (94.1$\times$) & 3.36$\times$ / 2.08$\times$ / 1.78$\times$ & 17.52 / 21.62 & 3,801 & 7.52e-08 \\
\code{BM-S5} Hertz 60k SP / AL & 180k & 2.32 (32c SP) & 1.037 / 1.917 & --- & 2.23$\times$ vs.\ 32c (SP) & 3.24 / 4.81 (4$\times$) & 569 & Converged \\
\code{BM-S5} 120k/240k SP & 360k--720k & --- & 3.58 / 6.15 & --- & Conv.\ (355 it) & 6.52 / 9.19 (4$\times$) & 697--921 & Converged \\
\code{BM-S6} \code{Fsi3} fine (100 st.) & 211k & --- & $3.418 \pm 0.001$ & --- & Coupled (16.7 it/st) & 4.98 (2$\times$) / 5.61 (4$\times$) & 569 & Converged \\
\midrule
\code{BM-S1} 4M (cached) & 12.0M & --- & $54.83 \pm 0.06$ & --- & 2$\times$: 1.37$\times$; 4$\times$: 2.49$\times$ & 40.07 (2$\times$) / 22.03 (4$\times$) & 7,897 & 62.2\% eff \\
\code{BM-S1} 16M (cached) & 48.0M & --- & $237.45 \pm 0.06$ & --- & 2$\times$: 1.59$\times$; 4$\times$: 2.78$\times$ & 149.58 (2$\times$) / 85.40 (4$\times$) & 29,657 & 69.5\% eff \\
\code{BM-S1} 32.77M (cap.) & 98.3M & --- & OOM (44.37/44.99 GiB) & --- & 4$\times$ vs.\ 2$\times$: 2.09$\times$ & 441.3 (2$\times$) / 211.6 (4$\times$) & 30,553 (2$\times$) & 104.3\% eff \\
\bottomrule
\end{tabular}
\tablenote{Note: \code{BM-S1} 1-core CPU GAMG = 349.29~s/step (65.1$\times$ speedup for 1$\times$ L40 \code{-fast}); 32-core CPU \code{PCG+DIC} = 51.34~s/step (9.57$\times$). \code{BM-S2} \code{cfrpThermal} reaches full convergence at 11,693 outer iters (413.33~s, $n=1$; within 0.488\% $\max\sigma_{\mathrm{eq}}$ of the initial 6,000-iter cap at 212.01~s); $^\dagger$the 15,000-iter cap run omitted VRAM polling (the corresponding 6,000-iter run recorded 2,490~MiB peak VRAM). \code{BM-S3} \code{cooksMembrane3D} 1M \code{-ref} ($n=1$) = 3,551.7~s/step (84.7$\times$ speedup, max rel.\ diff $= 8.70\times 10^{-9}$; 256k = 81.3$\times$, $1.30\times 10^{-8}$). With persistent AMG setup caching (\code{GNC\_PAM\_SETUP\_CACHE=1}), \code{BM-S1} 1M multi-GPU improves from $8.01 / 9.67$~s to $5.07 / 5.40$~s on $2\times$/$4\times$ L40 ($1.06\times$ positive speedup at $2\times$).}
\end{table*}

\FloatBarrier
\subsection{Device-Level \texorpdfstring{\code{nsys}}{nsys} Profiling and Weak Scaling Bottleneck Proof}
\label{sec:nsys_weak}

To pinpoint the exact hardware cause of the multi-GPU \code{-fast} slowdown, we collected five full-run NVIDIA Nsight Systems (\code{nsys}) device timelines on 1M-cell \code{BM-S1} ($1\times, 4\times, 6\times$ L40), \code{BM-S3 vessel3D} ($1\times$ L40), and \code{BM-S4 perforatedPlate3D} ($1\times$ L40), normalized by exact summed outer iterations.

\begin{figure*}[!tbp]
  \centering
  \includegraphics[width=\textwidth]{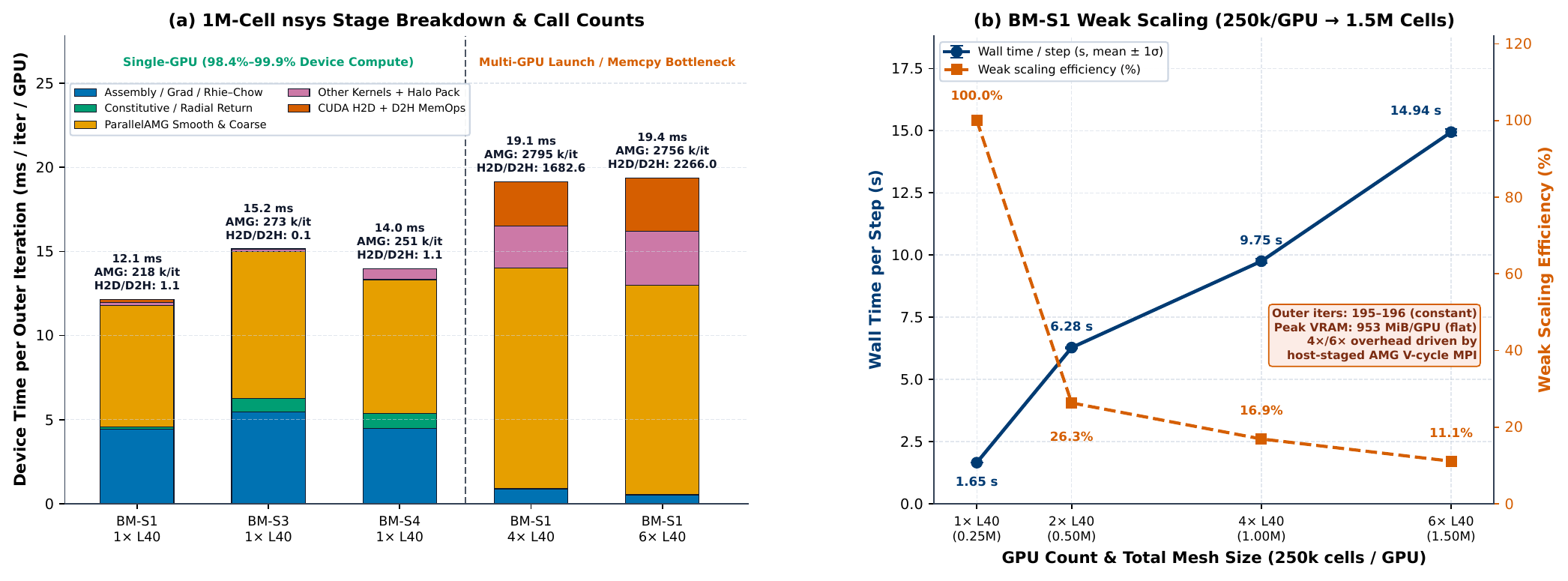}
  \caption{Device-level \code{nsys} profiling and weak scaling ($n=3$, mean $\pm 1\sigma$): (a) 1M-cell per-iteration device time breakdown demonstrating $98.4\%$--$99.9\%$ compute residency on $1\times$ L40 versus the $12.8\times$ AMG kernel-launch and $1{,}500\times$--$2{,}000\times$ H2D+D2H transfer surge on $4\times$/$6\times$ L40 despite $8.4\times$ assembly scaling; (b) \code{BM-S1} weak scaling ($250\text{k}$ cells/GPU up to $1.5\text{M}$ cells / $4.5\text{M}$ DOFs) showing constant outer iterations ($195$--$196$) and flat $953$~MiB/GPU VRAM alongside host-staged multi-GPU AMG synchronization overhead.}
  \label{fig:nsys_weak}
\end{figure*}

Figure~\ref{fig:nsys_weak}(a) reveals a sharp architectural dichotomy:
\begin{enumerate}
  \item \textbf{Near-ideal single-GPU compute residency ($98.4\%$--$99.9\%$)}: On $1\times$ L40, total H2D+D2H transfer time is negligible ($0.196$~ms/iter on \code{BM-S1}, $0.017$~ms/iter on \code{BM-S3}, $0.015$~ms/iter on \code{BM-S4}; $0.12$--$1.13$ calls/iter). Nonlinear Neo-Hookean ($5.30\%$, $0.802$~ms/iter) and $J_2$ radial-return ($6.45\%$, $0.900$~ms/iter) constitutive kernels add minimal cost, while FVM assembly/gradient/Rhie--Chow ($32.0\%$--$37.0\%$) and single-GPU AMG ($57.0\%$--$60.5\%$, $218$--$273$ kernels/iter) dominate cleanly.
  \item \textbf{Multi-GPU AMG launch and host-staged memcpy explosion}: Moving \code{BM-S1} from $1\times$ to $4\times$ and $6\times$ L40 scales FVM assembly/gradient kernels super-linearly from $4.42 \to 0.874 \to 0.525$~ms/iter/GPU ($8.4\times$ speedup at $6\times$ L40). However, the distributed \code{ParallelAmgPrecond} path switches to per-level host-staged MPI halo and coarsest-level exchanges, exploding from $218$ kernels/iter and $1.13$ H2D+D2H calls/iter on $1\times$ L40 to \textbf{2,795 kernels/iter/GPU (12.8$\times$)} and \textbf{1,683 H2D+D2H calls/iter/GPU} on $4\times$ L40 (\textbf{2,756 kernels} and \textbf{2,266 H2D+D2H calls/iter/GPU} on $6\times$ L40, a $1{,}500\times$--$2{,}000\times$ surge). With average micro-kernel durations of only $2$--$5$~microseconds on $167\text{k}$--$250\text{k}$ cells/GPU, host launch latency and synchronous PCIe transfers ($2.47$--$3.03$~ms/iter/GPU in MemOps plus synchronization stalls inside AMG smoothers) overwhelm the compute reduction. Furthermore, because GPU runs enforced exclusive device isolation without gating 1-min host load $< 2.0$, concurrent host CPU load can introduce secondary host-launch latency jitter specifically in this host-bound multi-GPU AMG regime, whereas single-GPU runs remain $98.4\%$--$99.9\%$ device-resident with $\mathrm{CV} \le 1.55\%$.
\end{enumerate}

Figure~\ref{fig:nsys_weak}(b) corroborates this diagnosis via \code{BM-S1} weak scaling at a constant $250\text{k}$ cells/GPU ($250\text{k} \to 500\text{k} \to 1.0\text{M} \to 1.5\text{M}$ cells / $4.5\text{M}$ DOFs across $1 \to 2 \to 4 \to 6\times$ L40). Although outer iterations ($195$--$196$) and peak per-GPU VRAM ($953$~MiB/GPU) stay completely flat across the $6\times$ problem growth, wall-clock time increases from $1.65 \pm 0.01$~s to $6.28 \to 9.75 \to 14.94 \pm 0.14$~s ($11.1\%$ weak efficiency at $6\times$ L40), directly reflecting the per-level host-staged MPI synchronization penalty.

\section{Discussion, Limitations, and Conclusions}
\label{sec:conclusions}

\subsection{Current Engineering Boundaries and Concrete Optimization Roadmap}

Our comprehensive analytical verification and 3D HPC measurements expose three specific engineering boundaries that guide immediate future work:
\begin{enumerate}
  \item \textbf{Multi-GPU AMG launch and halo fusion at small per-GPU cell counts}: While persistent setup caching (\code{GNC\_PAM\_SETUP\_CACHE=1}) already unlocks $2.49\times$--$2.78\times$ scaling on $4\text{M}$--$16\text{M}$ cells and $2.09\times$ super-linear scaling ($104.3\%$ efficiency) on $32.77\text{M}$-cell ($98.3\text{M}$ DOF) meshes, sub-million-cell partitions per GPU remain launch- and synchronization-bound. Further eliminating remaining coarse-level synchronization stalls requires (i) persistent CUDA Graph capture of the V-cycle to amortize $2$--$5$~microsecond micro-kernel launches, (ii) GPU-Direct remote direct memory access (RDMA) / NVLink batched halo exchanges on peer-to-peer-capable fabrics, and (iii) dynamic coarsening depth throttling once per-GPU cells drop below $\sim 10^4$.
  \item \textbf{Segregated near-incompressible locking ($\nu \to 0.499$)}: While GPU AMG sustains $76.5\times$ linear-solve acceleration at $\nu=0.49$ and \code{solvePressureEqn} in Updated Lagrangian \code{S3}/\code{S4} mitigates hydrostatic pressure checkerboarding, segregated outer iterations still scale with $\lambda/\mu$ ($202 \to 2{,}012$ at $\nu=0.49$, rising steeply toward $\nu \to 0.499$). Integrating a GPU-native $3\times 3$ block-coupled FVM assembly~\cite{Cardiff2016BlockCoupled} or Newton--Krylov outer acceleration represents the natural path for thin-shell bending and $\nu \ge 0.495$ rubber elasticity.
  \item \textbf{Full-node multi-socket CPU comparisons and compressible FSI extension}: Extending our controlled host-idle CPU scaling suite beyond 100 cores to full 192-core dual-socket partitions and coupling \code{gncSolids4Foam} with our compressible density-based solver (\code{gncHisa}) for transonic aeroelasticity and three-field aero-thermo-elastic FSI in companion Paper~5 define direct next steps.
\end{enumerate}

\subsection{Conclusions}

We have designed, verified, and benchmarked \code{gncSolids4Foam}, a zero-dependency, GPU-native finite volume computational solid mechanics and partitioned incompressible FSI suite spanning stages \code{S0}--\code{S6}. Compiled into 10 isolated \code{.cu} translation units (229 compiled \code{--fmad=false} kernels: 217 core \code{S0}--\code{S6} SASS-ledger kernels plus 12 \code{S6} fluid-extension kernels) with zero OpenFOAM, PETSc, AmgX, or \code{solids4foam} runtime links, the suite preserves 0-diff binary invariance across pre-existing SASS kernels, attains 0-ULP bitwise parity against unpatched upstream \code{solids4foam} across serial and multi-GPU ($N_p = 2, 4$) cases, kills 16/16 mandatory mutation gates, and achieves sub-1\% to machine-precision accuracy across Kirsch, Timoshenko, finite-strain objectivity, pressurized vessel, Cook's Membrane, Hill (1950), finite-strain $J_2$, damped Uzawa Hertz contact ($0.339\%$ peak error, $7{,}012\times$ gap cut), \code{perpendicularFlap} (7-digit 2-GPU AMI parity), and \code{HronTurekFsi3} K\'arm\'an vortex shedding ($f = 5.373$~Hz inside the $5.30\text{--}5.50$~Hz Turek--Hron reference band). Across 303 controlled 1M--32.77M-cell 3D benchmarks (1-min host load $< 2.0$ on all 54 CPU runs; exclusive GPU idle VRAM $\le 100$~MiB on all 249 GPU runs), a single NVIDIA L40 in \code{-fast} GPU AMG mode runs $46.2\times$--$94.1\times$ faster than GPU \code{-ref} (maximum relative difference $\le 4.64\times 10^{-6}$, including $84.7\times$ on 1M-cell \code{cooksMembrane3D}), outperforms 100 AMD EPYC 9684X cores by $1.33\times$--$3.00\times$ ($2.60\times$--$4.37\times$ vs.\ 32 cores; $2.23\times$ vs.\ 32 cores on converged Hertz contact) within $2.27$--$3.71$~GiB VRAM and $98.4\%$--$99.9\%$ compute residency, and scales with persistent setup caching to $2.78\times$ on $16\text{M}$ cells ($69.5\%$ efficiency) and $2.09\times$ ($104.3\%$ super-linear efficiency from $2\times \to 4\times$ L40) on capacity-bound $32.77\text{M}$-cell ($98.3\text{M}$ DOF) problems. This establishes a rigorous, deterministic, and reproducible foundation for GPU-native finite-volume computational solid mechanics and FSI.

\section*{CRediT Authorship Contribution Statement}
\textbf{Shang-Chih Lin}: Conceptualization, Methodology, Software, Validation, Formal analysis, Investigation, Data curation, Visualization, Writing -- original draft. \textbf{Ray-Bing Chen}: Formal analysis, Methodology, Validation, Supervision, Writing -- review \& editing. \textbf{Chih-Yung Wu}: Conceptualization, Resources, Supervision, Project administration, Writing -- review \& editing.

\section*{Declaration of Competing Interest}
The authors declare that they have no known competing financial interests or personal relationships that could have appeared to influence the work reported in this paper.

\section*{Funding}
This research did not receive any specific grant from funding agencies in the public, commercial, or not-for-profit sectors.

\section*{Data Availability}
The complete analytical verification and 3D HPC benchmark ledger, all 25 Secure Hash Algorithm 256-bit (SHA-256)-verified processed tab-separated value (TSV) benchmark logs (plus 20 FSI3 spatial snapshots across 523 checksummed files), case input dictionaries, and Python figure/table reproduction scripts are prepared for archival public repository release (Zenodo) alongside publication and are made available to editors and reviewers during peer review.

\setlength{\bibsep}{1.5pt plus 0.3ex}
\bibliographystyle{elsarticle-num}
\bibliography{references}

\end{document}